\documentclass[english,12pt]{article}
          \usepackage{babel}
          \usepackage[T1]{fontenc}
          \usepackage[utf8]{inputenc}
          \usepackage{pslatex}
          \usepackage{makeidx}
          \usepackage[export]{adjustbox}
          \usepackage[dvipsnames]{xcolor}
          \usepackage{amsmath}
          \usepackage{amssymb}
          \usepackage{longtable}
          \usepackage{placeins}
          \usepackage{natbib}
          \usepackage{float}
\begin{document}
\begin{flushright}
\textit{ACTA ASTRONOMICA}\\
Vol.0 (2026) pp.1-
\end{flushright}
\bigskip

\begin{center}
{\bf Hot Spot Manifestation in Eclipsing Dwarf Nova Z Chamaeleontis}\\
\vspace{0.8cm}
{B. ~K~i~r~p~l~u~k$^{1}$ \& K. ~B~\k{a}~k~o~w~s~k~a$^{1}$}\\
\vspace{0.5cm}
\begin{small}
{$^1$ Institute of Astronomy, Faculty of Physics, Astronomy and Informatics,\\
Nicolaus Copernicus University, ul. Grudzi\k{a}dzka 5,
87-100 Toru\'{n}, Poland}\\
\end{small}
{\tt e-mail: bakowska@umk.pl}\\
~\\
\end{center}

\begin{abstract}  
We present results on the variability of the hot spot brightness in Z Cha, using data from the Transiting Exoplanet Survey et Satellite (TESS). Our analysis includes 17 TESS sectors, covering more than 9000 hours of observations. This provides a unique opportunity to study how the hot spot behaves during different activity states of Z Cha. We used Smak's eclipse light curve decomposition method to find the daily hot spot brightness during quiescence, five outbursts, and two superoutbursts. Our findings show that the hot spot contribution is higher in quiescence ($\sim 20\% $–$ 25\%$) than in outbursts ($\sim 5\%$). The hot spot variability during superoutbursts is more complex than during normal outbursts. Ultimately, these observational results confirm the enhanced mass transfer (EMT) model for dwarf nova systems.

\end{abstract}

\section{Introduction}

Cataclysmic variables (CVs) are close binary systems with a white dwarf as the primary component and usually a low-mass main-sequence donor as the secondary component. The secondary component fills its Roche lobe, causing mass to flow through the Lagrangian $L_1$ point and resulting in the formation of an accretion disk around the white dwarf. The point where a stream of matter collides with an accretion disk is called a hot spot (Warner, 1995).

Dwarf novae (DNe) are a subclass of cataclysmic variables (CVs) that show frequent, recurring outbursts. Within this group, SU UMa-type binaries are a specific class, and they feature two types of events: short, normal outbursts and less frequent superoutbursts. These superoutbursts last longer and are about one magnitude brighter than normal ones. During a superoutburst, their light curves display distinct, sawtooth-shaped modulations called superhumps (B\k{a}kowska et al., 2017; B\k{a}kowska et al., 2025).

Additionally, some CVs show eclipses due to a high orbital inclination, when the secondary component periodically obscures the accretion disk, the hot spot, and the white dwarf. The intricate structure of the eclipses allows us to study the properties of the CVs using the light curve decomposition method (Smak, 1994a).

Eclipses in Z Chamaeleontis (Z Cha) was discovered by Mumford (1971) with a period 107 min (0.0744994 d). Warner (1974) noted that Z Cha exhibits two distinct types of outburst: normal outburst and superoutburst. Smak (2007) applied the light curve decomposition method to Z Cha, demonstrating that the hot spot amplitude decreases significantly at the start of a superoutburst. Notably, the mass transfer rate at the beginning of the superoutburst is roughly 60 times higher than during quiescence, and it slowly decreases in comparison to the observed luminosity (Smak, 2008a), which supports the model, where outbursts are a consequence of enhanced mass transfer (EMT). 

In the last decade, the TESS satellite has provided a large number of continuous light curves that can be used not only for detecting possible transits but also for studying variable stars such as CVs. In this work, we analysed a large set of TESS data to investigate hot spot manifestation in Z Cha using Smak's decomposition method.

\section{TESS satellite data}
Z Cha was observed by the TESS satellite in 17 sectors, as presented in Table\,1. During these runs, all exposures were acquired in short-cadence (SC) mode with an exposure time of 2 min. The light curves were downloaded from the MAST Portal \footnote{https://mast.stsci.edu}, and processed using standard procedures in {the Lightkurve v1.9 package (Lightkurve Collaboration, 2018). We visually reviewed the data to eliminate measurements influenced by scattered light. In total, we acquired 273 341 exposures (9111.37 hours of observations). The fluxes were converted to magnitudes using Pogson's equation. Light curves of Z Cha from the TESS sectors are shown in the upper panels of Fig.\,2 to Fig.\,18. In this work, we use the day number BJD-2450000 convention for better readability. Table\,1 presents the TESS observation log, listing sector numbers, start and end times, sector length, observed activity state, and the brightness amplitude.

\begin{table*}[!ht]
\label{Table2}
 \centering
 \begin{small}
  \caption{Summary of data taken from TESS sectors used in this work, presented with the start and the end dates, corresponding BJD times, duration of each sector, observed activity and amplitude of brightness of Z Cha.}
\bigskip
  \begin{tabular}{@{}|l|c|c|c|c|c|c|c|@{}}
  \hline
TESS & Date & Date of start   & Date of end   & Duration    & Activity & Amplitude \\
sector &  & BJD - 2450000 & BJD - 2450000      &      [d]        &  &  [mag] \\
\hline            
3 & Sep 2018 - Oct 2018 & 8382.04 & 8409.38 & 27.34 & Superoutburst & 3.50 \\ % 2min 12507
6 & Dec 2018 - Jan 2019 & 8468.27 & 8490.04 & 21.77 & Outburst & 2.50 \\ % 2min 14477
10 & Mar 2019 - Apr 2019 & 8569.44 & 8595.68 & 26.24 & Quiescence & 1.00 \\ % 2min 14724
11 & Apr 2019 - May 2019 & 8596.78 & 8623.89 & 27.11 & Quiescence & 0.75 \\ % 2min 11700
12 & May 2019 - Jun 2019 & 8624.96 & 8652.89 & 27.93 & Superoutburst & 3.50 \\ % 2,4,6min 14143
13 & Jun 2019 - Jul 2019 & 8653.92 & 8682.36 & 28.44 & Quiescence & 1.00 \\ % 2min 17208
27 & Jul 2020 - Jul 2020 & 9036.28 & 9060.64 & 24.36 & Quiescence & 0.75 \\ % 2min 15673
30 & Sep 2020 - Oct 2020 & 9115.88 & 9143.21 & 27.33 & Outburst & 2.25 \\ % 2min 16726
33 & Dec 2020 - Jan 2021 & 9201.73 & 9227.57 & 25.84 & Outburst & 2.75 \\ % 2min 17437
37 & Apr 2021 - Apr 2021 & 9307.25 & 9332.58 & 25.33 & Quiescence & 1.00 \\ % 2min 14874
38 & Apr 2021 - May 2021 & 9333.85 & 9360.55 & 26.70 & Quiescence & 0.75 \\ % 2min 15320
39 & May 2021 - Jun 2021 & 9361.77 & 9389.72 & 27.95 & Outburst & 3.00 \\ % 2min 19299
87 & Dec 2024 - Jan 2025 & 10663.04 & 10689.94 & 26.90 & Quiescence & 1.00 \\ % 2min 13798
90 & Mar 2025 - Apr 2025 & 10747.16 & 10775.08 & 27.92 & Quiescence & 1.00 \\ % 2min 17210
93 & Jun 2025 - Jun 2025 & 10829.87 & 10856.03 & 26.16 & Outburst & 2.50 \\ % 2min 15377
94 & Jun 2025 - Jul 2025 & 10856.26 & 10882.12 & 25.86 & Quiescence & 1.25 \\ % 2min 14620
97 & Sep 2025 - Nov 2025 & 10933.66 & 10988.28 & 54.62 & Quiescence & 0.75 \\ % 2min 28248
\hline            
\end{tabular}
 \end{small}
\end{table*} 

Each TESS sector light curve was divided into single-day blocks and labeled by the eclipse group number, i.e. the number of the eclipse group 3\_386 means the last three digits of the BJD date 386 from sector 3. In the rare cases where changes in the shape of the eclipse light curve were significant over the course of one day, the eclipse data points were divided into two or three subgroups, each identified by a letter (i.e., 3\_392A, 3\_392 B, etc.). In the outburst cases, a linear function was fitted to the eclipse light curves to remove the trend of global brightness changes. The remaining light curves of the eclipses were phased using the orbital period of 0.0745 d.

\section{Results}

The decomposition method, invented by Smak (1994a), allows one to disentangle eclipse light curve into two light curves: the hot spot and the accretion disk part. The theoretical shape of the hot spot light curve was given by Paczy\'{n}ski and Schwarzenberg-Czerny (1980):

\begin{equation}
    l^*_{s,o}(\phi) = A_{s,max}[1 - u + u \cos(\phi - \phi_{max})]\cos(\phi - \phi_{max}),
\end{equation}

\noindent
where $u=0.6$ is the limb darkening coefficient, and it is always fitted to the uneclipsed parts of the hot spot light curve. For each eclipse group, we used Smak's decomposition method to obtain separate light curves of the hot spot and the accretion disk. In Fig.\,1 there are presented four examples of the decomposition of the light curve of Z Cha into the hot spot and the disk components. On the upper panels, labeled 629, 635A, 636 and 646, there observed data points (open circles), fitted light curve (grey line) and reconstructed disk light curve (black line). A manifestation of the hot spot with the brightness between $\sim 5\% - 20\%$ is shown on the four lower panels of 629, 635A, 636 and 646 figures.
 
\begin{figure}[!ht]
\centering
\includegraphics[width=0.9\textwidth]{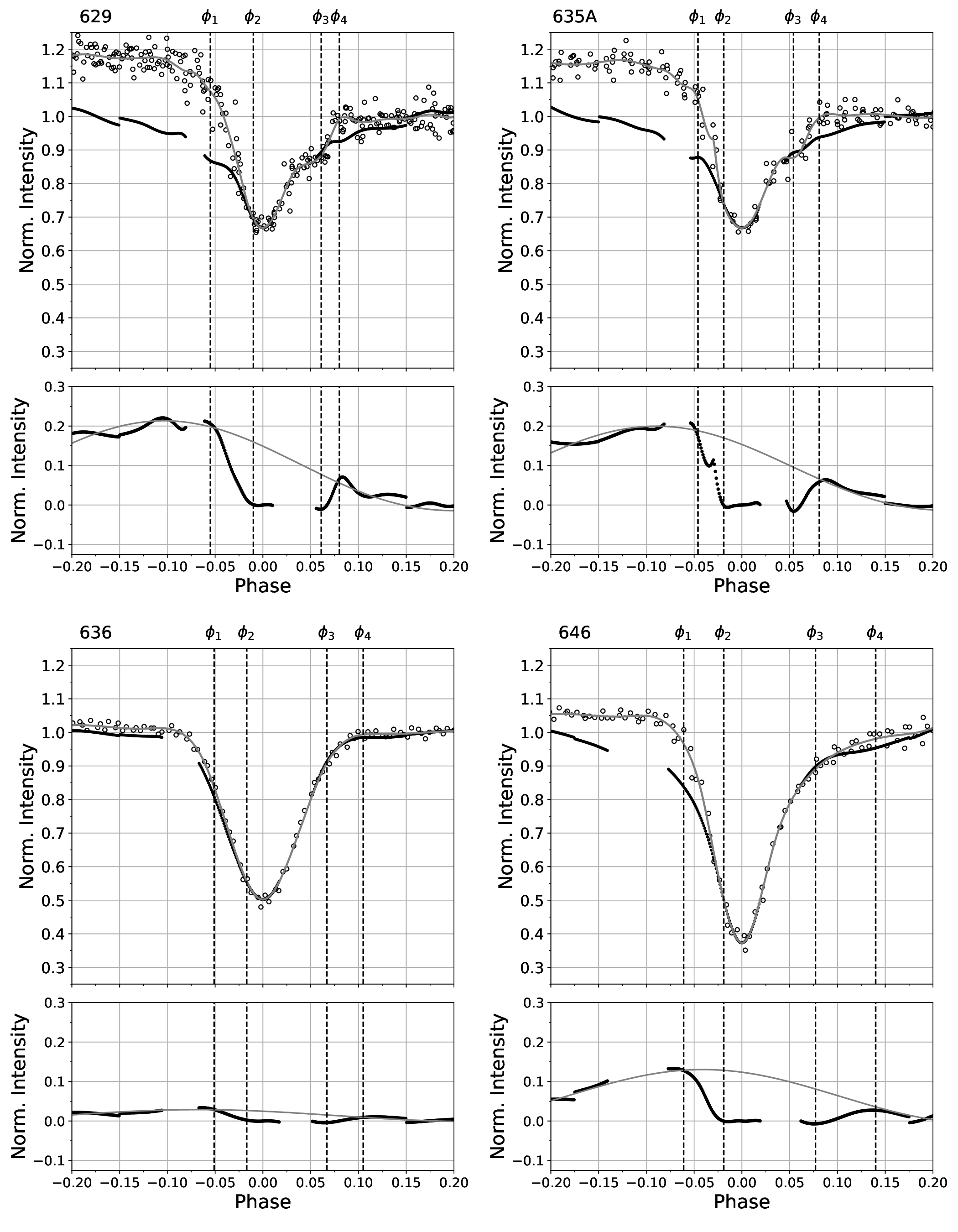}
\caption{Decomposition of the light curve of Z Cha into the hot spot and the disk components for days 629, 635A, 636, and 646 of TESS sector 12. In the top panels, the light-curve data points are marked as open circles, the grey line is a smooth curve fitted to the data points, and the black line is a reconstructed disk light curve. In the bottom panels, the grey line is the best fit to the theoretical shape of the hot spot given by Eq.\,1, and the black line is a reconstructed hot spot light curve.}
\end{figure}

Using the decomposition method, we derived hot spot amplitudes, phases of hot spot maximum brightness, and phases of contact between Z Cha components, and details are presented in Table\,2 to Table\,18, separately for each sector, where $A_{s,max}$ is the hot spot amplitude, $\phi_{max}$ is the phase of the hot spot maximum, and $\phi_1$, $\phi_2$, $\phi_3$, $\phi_4$ are phases of contacts.

In sector 3, at the beginning Z Cha was in the quiescent stage with a constant brightness. On 8392 BJD, the superoutburst started, and the star's brightness increased from $\sim 15.25$ mag to $\sim 12.5$ mag. The return to quiescence after superoutburst was not observed in this sector. The brightness of the hot spot remained always above $\sim 20\%$ during the quiescence stage. At the beginning of superoutburst, the hot spot brightness dropped to $\sim 11.7\%$, and was changing by about $\sim 10\%$ during the second half of superoutburst. For this sector, the global light curve and daily hot spot brightness are presented in Fig.\,2, and the derived hot spot parameters are displayed in Table\,2.

In sector 6, Z Cha was at quiescence with constant brightness followed by an outburst, where its brightness increased from about $\sim 15$ mag in quiescence to $\sim 13.5$ mag at outburst maximum. The outburst began around BJD 8482, and the star returned to quiescence around BJD 8486. The hot spot's brightness remained at around $\sim 20-25\%$ in quiescence. At the outburst maximum, the hot spot brightness dropped to about $\sim 3\%$, then returned to about $\sim 20\%$. The light curve and daily hot spot brightness are presented in Fig.\,3, and hot spot parameters are presented in Table\,3.

In sector 10, Z Cha was caught again at quiescence with constant brightness about $\sim 15$ mag. The hot spot's brightness remained at around $\sim 20-25\%$ in quiescence. The light curve and daily hot spot brightness are presented in Fig.\,4, and hot spot parameters are presented in Table\,4.

In sector 11, Z Cha was still at quiescence with constant brightness about $\sim 15.25$ mag. The brightness of the hot spot remained around $\sim 22-25\%$ in quiescence. The light curve and daily hot spot brightness are presented in Fig.\,4, and hot spot parameters are presented in Table\,5.

In Sector 12, Z Cha shows a quiescence with constant brightness and a superoutburst, where brightness increased from about 15 mag in quiescence to 12.25 mag at superoutburst maxima. The superoutburst starts about BJD 8636, and the returns to quiescence after BJD 8650-8651. The brightness of the hot spot remained above around 20\% in quiescence. At the beginning of superoutburst, the hot spot brightness dropped to about 3\%, and was variable by about 10\% in the second half of superoutburst. In the quiescence after superoutburst a hump appear in light curve combined with variability of the hot spot brightness larger than 15\%. The light curve and daily hot spot brightness are presented in Fig.\,6, and hot spot parameters are presented in Table\,6.

In sector 13, Z Cha was at quiescence, but the star brightness varied between $\sim 15 - 16$ mag. The object also showed fading humps after the superoutburst detected in sector 12. The brightness of the hot spot was changing significantly by a value of about $\sim 15\%$. The higher values of the hot spot brightness coincided to humps maxima, and the lower hot spot brightness coincided with minima between humps in the light curve. Before the end of sector 13 (after BJD 8678), the hot spot brightness stabilised, and humps in the light curve no longer occurred. The light curve and daily hot spot brightness are presented in Fig.\,7, and hot spot parameters are presented in Table\,7.

In sector 27, Z Cha was at quiescence with constant brightness about $\sim 15.25$ mag. The brightness of the hot spot remained at around $\sim 20\% - 24\%$. The light curve and daily hot spot brightness are presented in Fig.\,8, and hot spot parameters are presented in Table\,8.

In sector 30, Z Cha was at quiescence with constant brightness, followed by an outburst, where the brightness increased from about $\sim 15.25$ mag in quiescence to $\sim 13.6$ mag at outburst maximum. The outburst of the star began around BJD 9129-9130, and the object returned to quiescence around BJD 9133. The brightness of the hot spot was around $\sim 21\% - 25\%$ in quiescence. At the outburst maximum, the hot spot brightness dropped to about $\sim 5\%$, and after the outburst, the spot quickly increased its brightness back to the value of about $\sim 20\% - 25\%$. The light curve and daily hot spot brightness are presented in Fig.\,9, and hot spot parameters are presented in Table\,9.

In sector 33, Z Cha started again at a quiescence with constant brightness, followed by an outburst, where brightness increased from about $\sim 15.25$ mag in quiescence to $\sim 13.25$ mag at outburst maximum. The outburst began around BJD 9203-9204, and the object returned to its quiescence after BJD 9209. The brightness of the hot spot was $\sim 22\%$ before this outburst. At the outburst maximum, the hot spot brightness dropped to about $\sim 7\%$, and after the outburst, the spot brightness returned to about $\sim 21\%  -25\%$. The light curve and daily hot spot brightness are presented in Fig.\,10, and hot spot parameters are presented in Table\,10.

In sector 37, Z Cha was at quiescence with a constant brightness of about $\sim 15.25$ mag. The brightness of the hot spot remained around $\sim 20\% - 24\%$ during quiescence. On the last day, BJD 9332, the brightness of the star increased, and the hot-spot brightness dropped to $\sim 17\%$. The light curve and daily hot spot brightness are presented in Fig.\,11, and hot spot parameters are presented in Table\,11.

In sector 38, Z Cha remained at quiescence with the same as in the previous sector, constant brightness of about $\sim 15.25$ mag. The brightness of the hot spot was changing from about $\sim 19\%$ to $\sim 27\%$. The light curve and daily hot spot brightness are presented in Fig.\,12, and hot spot parameters are presented in Table\,12.

In sector 39, Z Cha was detected during quiescence with constant brightness followed by an outburst, where the star's brightness increased from about $\sim 15.25$ mag in quiescence to $\sim 13.0$ mag at outburst maximum. The outburst began around BJD 9381 and the object returned to quiescence around BJD 9385. The brightness of the hot spot remained around $\sim 21\%  - 25\%$ in quiescence before outburst. At the outburst maximum, the hot spot brightness dropped abruptly to $\sim 3\%$. After the outburst, the hot spot brightness returned quickly to its typical brightness of about $\sim 20\% - 24\%$. The light curve and daily hot spot brightness are presented in Fig.\,13, and hot spot parameters are presented in Table\,13.

In sector 87, Z Cha was at quiescence with a constant brightness of about $\sim 15.25$ mag. The brightness of the hot spot slightly varied from about $\sim 9\%$ to $\sim 17\%$. The light curve and daily hot spot brightness are presented in Fig.\,14, and hot spot parameters are presented in Table\,14.

In sector 90, Z Cha was caught at quiescence with a constant brightness of about $\sim 15$ mag. The brightness of the hot spot was changing from about $\sim 18\%$ to $\sim 24\%$. The light curve and daily hot spot brightness are presented in Fig.\,15, and hot spot parameters are presented in Table\,15.

In sector 93, Z Cha was at quiescence with small changes in brightness followed by an outburst, where the object brightness increased from about $\sim 15$ mag to $\sim 13.5$ mag at outburst maximum. The outburst of Z Cha began around BJD 10853, and the star's return to quiescence was not observed in sector 93. In the quiescence before outburst, the brightness of the hot spot varied from $\sim 6\%$ to $\sim 18\%$. At the outburst maximum, the hot spot brightness dropped to about $\sim 3\%$. The light curve and daily hot spot brightness are presented in Fig.\,16, and hot spot parameters are presented in Table\,16.

In sector 94, Z Cha was at quiescence with a brightness between $\sim 15-15.25$ mag. The brightness of the hot spot was changing from about $\sim 15\%$ to $\sim 23\%$. The light curve and daily hot spot brightness are presented in Fig.\,17, and hot spot parameters are presented in Table\,17.

In sector 97, Z Cha was again at quiescence brightness of about $\sim 15$ mag. The brightness of the hot spot slightly varied from about $\sim 17\%$ to $\sim 23\%$. The light curve and daily hot spot brightness are presented in Fig.\,18, and hot spot parameters are presented in Table\,18.

%%%%%%%%%%%%%%%

\section{Discussion}
\subsection{Models of dwarf novae outbursts}

For several decades, academic discourse surrounding DNe superoutbursts mechanisms has been characterized by intense debate between the enhanced mass transfer (EMT) and thermal-tidal instability (TTI) models. Analysis of eclipsing DNe (Smak 1994b, 1994c, 2007, 2008a, 2008b, B\k{a}kowska and Olech 2014) showed that hot spot brightness can change significantly during outbursts and superoutbursts. Furthermore, this behavior varies among individual systems; for instance, in HT Cas, EX Dra, and V2051 Oph, the hot spot brightness is low during quiescence but increases significantly during outbursts. Conversely, in Z Cha, IY UMa, OY Car, and IP Peg, the hot spot remains bright during quiescence and exhibits variability throughout outbursts.

It is worth noting that Smak (1995) demonstrated that the hot spot in Z Cha and U Gem becomes brighter during outbursts compared to quiescence. In contrast, B\k{a}kowska and Olech (2014) reported for HT Cas that an elevated hot spot brightness occurs specifically during superoutburst than in quiescence.

Another crucial aspect concerns how variations in the mass-transfer stream affect the accretion disk structure and, consequently, alter the observational manifestations of the hot spot. For instance, Rolfe et al. (2005) presented the Doppler tomography of IY UMa to demonstrate how the accretion disk structure can affect the observed amplitude of the orbital hump, while also highlighting the inherent variability of the hot spot brightness.

The TTI model (Osaki 1989) attributes superoutbursts to the mutual interaction between disk heating and tidal effects. A fundamental assumption of this model is a constant mass-transfer rate from the secondary star, and consequently, all observed variability is driven entirely by the disk (see Osaki 1996, 2005 for reviews). In contrast, the EMT model, proposed by Vogt (1983) and further developed by Osaki (1985) and Smak (1991), postulates that superoutbursts are driven by variable mass transfer from the secondary star. However, the precise mechanisms governing irradiation-induced mass transfer enhancement remain poorly understood. For instance, the hydrodynamic simulations of irradiated secondaries by Viallet and Hameury (2007) indicated that illumination elevates the mass flow rate for only a few days. While this timescale is insufficient to sustain a full-length superoutburst, the resulting burst-like activity aligns well with the observed pattern of normal outbursts. Regarding this problem, Smak (2017) noted that theoretical models of irradiation-driven mass transfer are still inconclusive and controversial. Therefore, Smak argued that this issue must be resolved through direct observations of eclipsing systems.

\subsection{Z Cha}

In the case of IY UMa, a system similar to Z Cha, the hot spot flux contribution decreases from approximately $\sim 40\%$ during quiescence to roughly $\sim 24\%$ in outburst (B\k{a}kowska and Olech, 2015). We observed a comparable trend in Z Cha, where the hot spot contribution similarly declines from $\sim 20\% - 25\%$ to about $\sim 5\%$ during outbursts. Smak (1993) claimed that in outbursts, the brightness of the hot spot decreases proportionally to the increase in observed system brightness. As the disk becomes hot and luminous, the hot spot is no longer clearly visible against this bright background. Our findings for the outbursts behavior of Z Cha consistently confirm the predictions outlined in Smak’s model.

Smak (1995) reported that the mass flow rate in Z Cha increases 2–3 days following the outburst peak; however, he also noted significant data scatter, which precludes a definitive conclusion. A further study of Z Cha by Smak (2007) indicated that mass transfer is enhanced at the beginning of a superoutburst, preceding the appearance of superhumps, while the hot spot remains notably weak or even undetected. Our results revealed a highly consistent behavior regarding the hot spot manifestation in Z Cha.

Smak (1994b, 2007) postulated that during quiescence, the accretion disk in Z Cha was relatively cool and optically thin; consequently, its contribution to the total flux was minimal, so the hot spot was clearly visible and its eclipses were easy to separate. This behavior was confirmed by our data from all TESS sectors; when Z Cha was in a quiescent state, the hot spot was clearly visible, and its the fractional contribution consistently remained at approximately $20\%$.

During superoutbursts, the hot spot brightness initially decreases as the total system brightness increases, just like in outbursts. Then, the hot disk irradiates the donor star, causing a sudden, burst-like increase in the mass transfer rate. A portion of this matter overflows the disk, which is observed as superhumps. The disk then heats up again and emits another pulse of radiation, triggering the next wave of matter—though this one is smaller than the previous one. This cyclical process creates a pulsating mass flow, which one can see as hot spot brightness fluctuations during the second phase of the superoutburst. After the superoutburst, the subsequent waves of matter become progressively smaller (Smak 2009). Over time, this leads to the stabilization of the hot spot’s brightness, as clearly shown for Z Cha in section 13.

\bigskip

\newpage
\begin{figure}[!ht]
\centering
\includegraphics[width=0.95\textwidth]{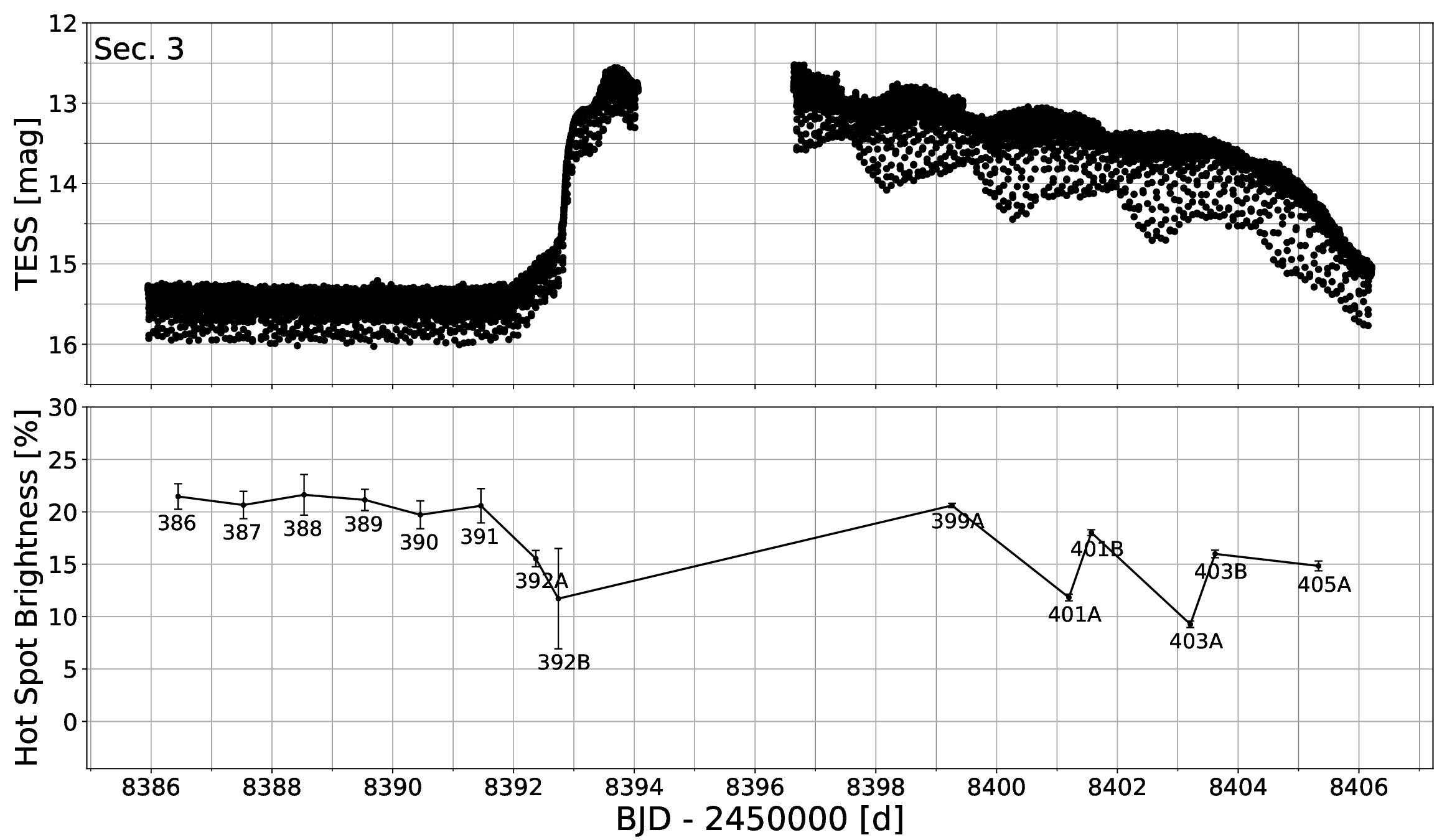}
\caption{TESS sector 3 light curve (top panel) and the corresponding daily hot spot brightness percentage (bottom panel).}
\end{figure}

\begin{figure}[!ht]
\centering
\includegraphics[width=0.95\textwidth]{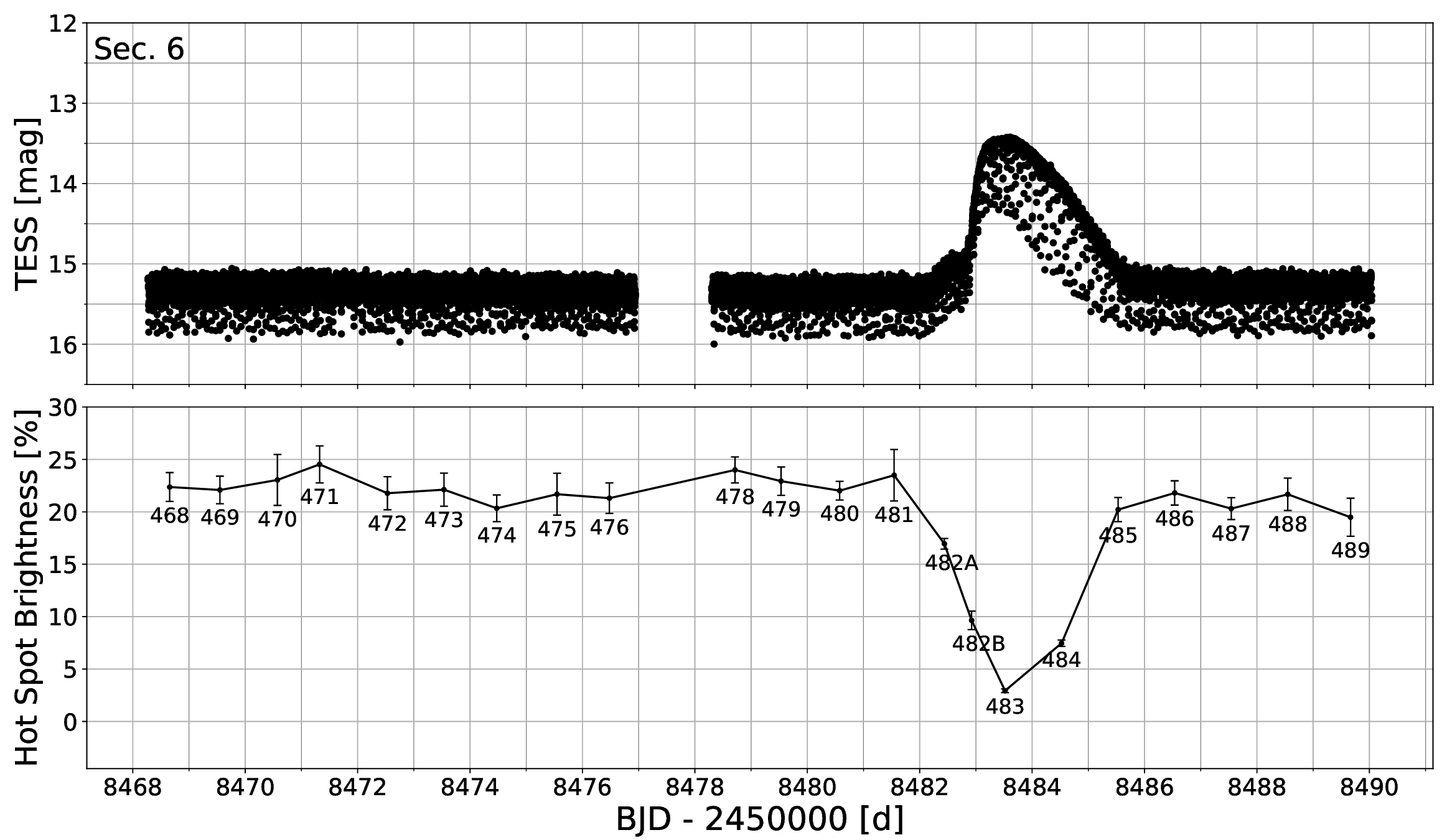}
\caption{TESS sector 6 light curve (top panel) and the corresponding daily hot spot brightness percentage (bottom panel).}
\end{figure} 

\begin{figure}[!ht]
\centering
\includegraphics[width=0.95\textwidth]{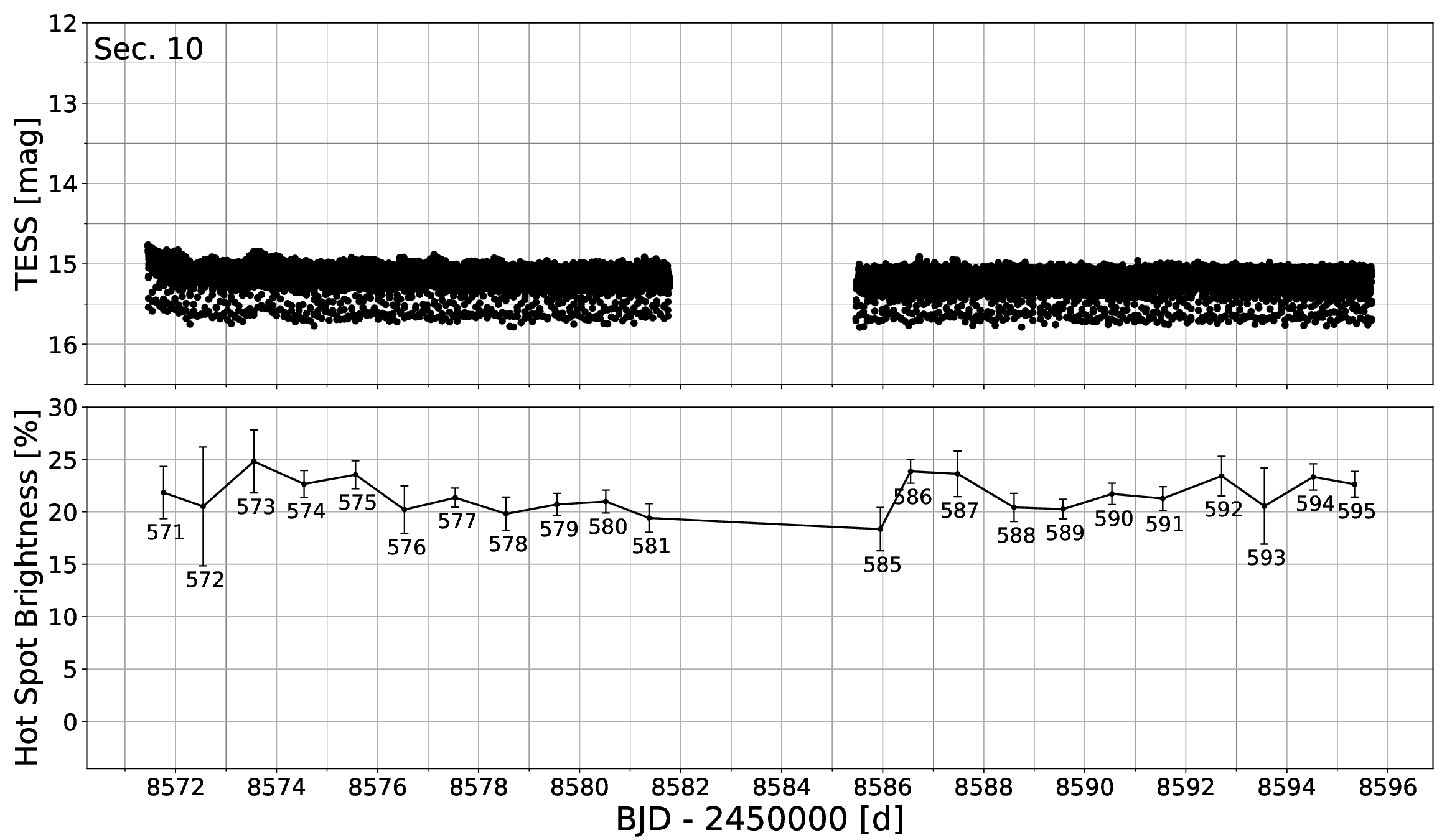}
\caption{TESS sector 10 light curve (top panel) and the corresponding daily hot spot brightness percentage (bottom panel).}
\end{figure} 

\begin{figure}[!ht]
\centering
\includegraphics[width=0.95\textwidth]{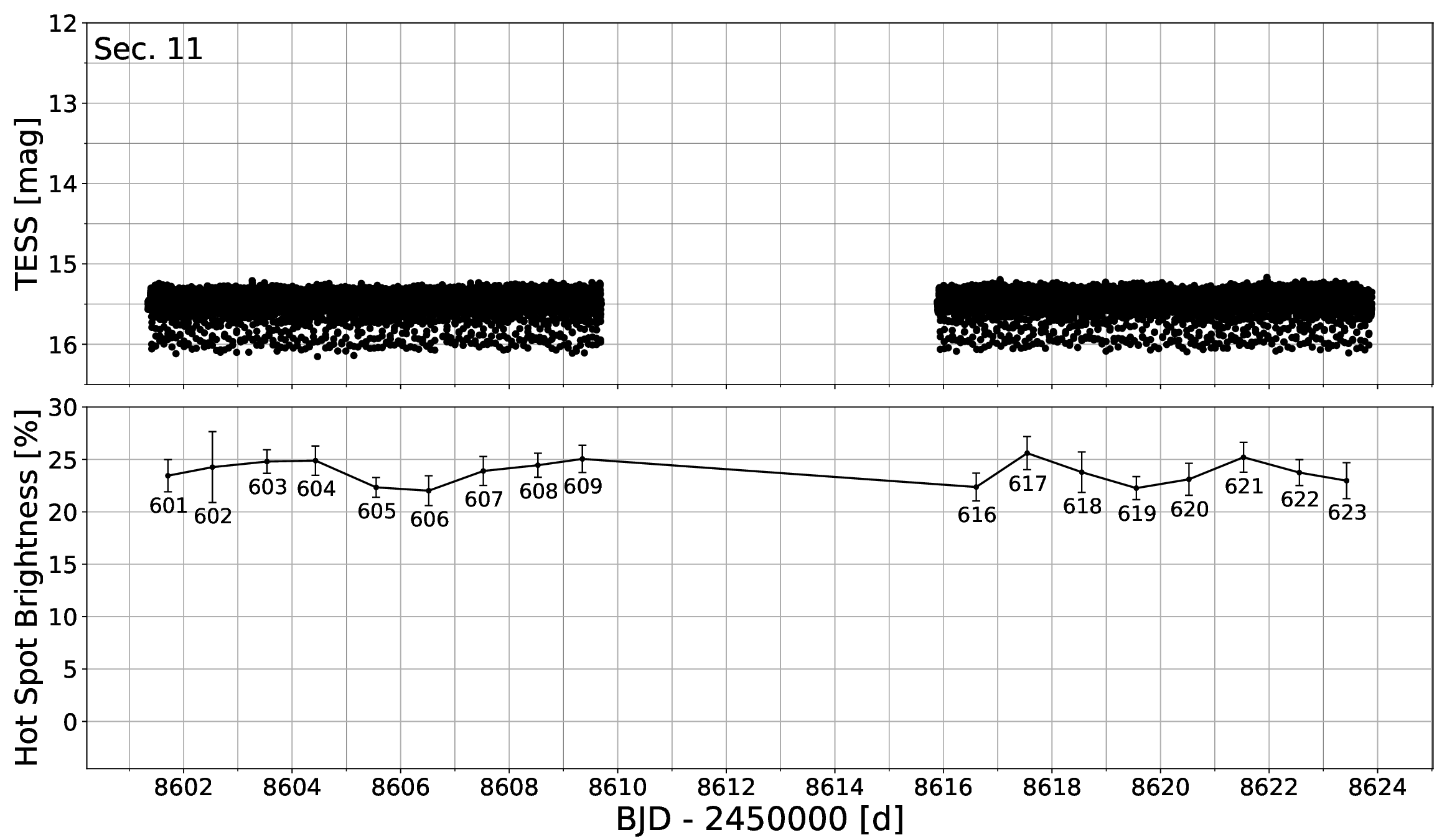}
\caption{TESS sector 11 light curve (top panel) and the corresponding daily hot spot brightness percentage (bottom panel).}
\end{figure}

\begin{figure}[!ht]
\centering
\includegraphics[width=0.9\textwidth]{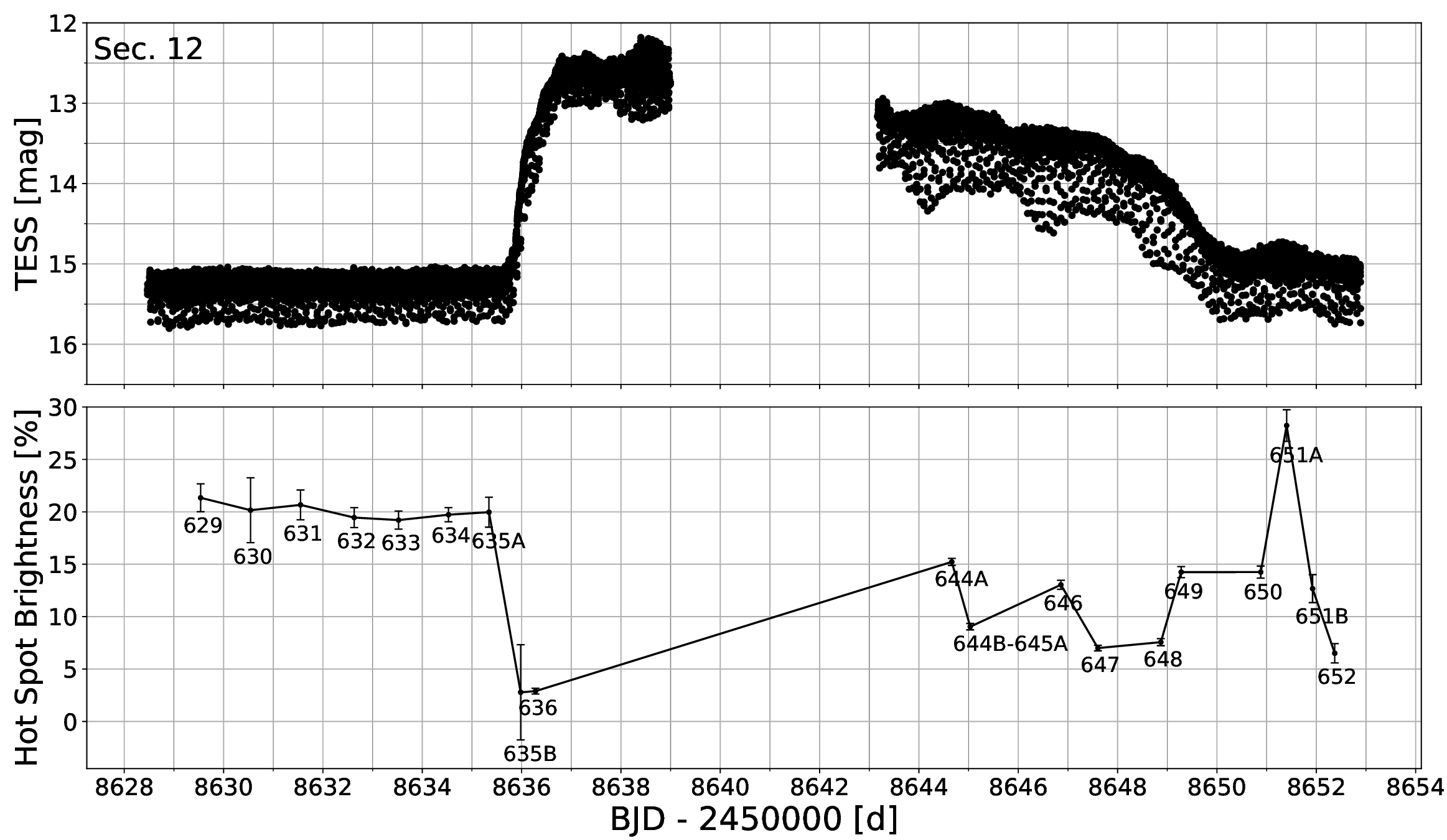}
\caption{TESS sector 12 light curve (top panel) and the corresponding daily hot spot brightness percentage (bottom panel).}
\end{figure}

\begin{figure}[!ht]
\centering
\includegraphics[width=0.95\textwidth]{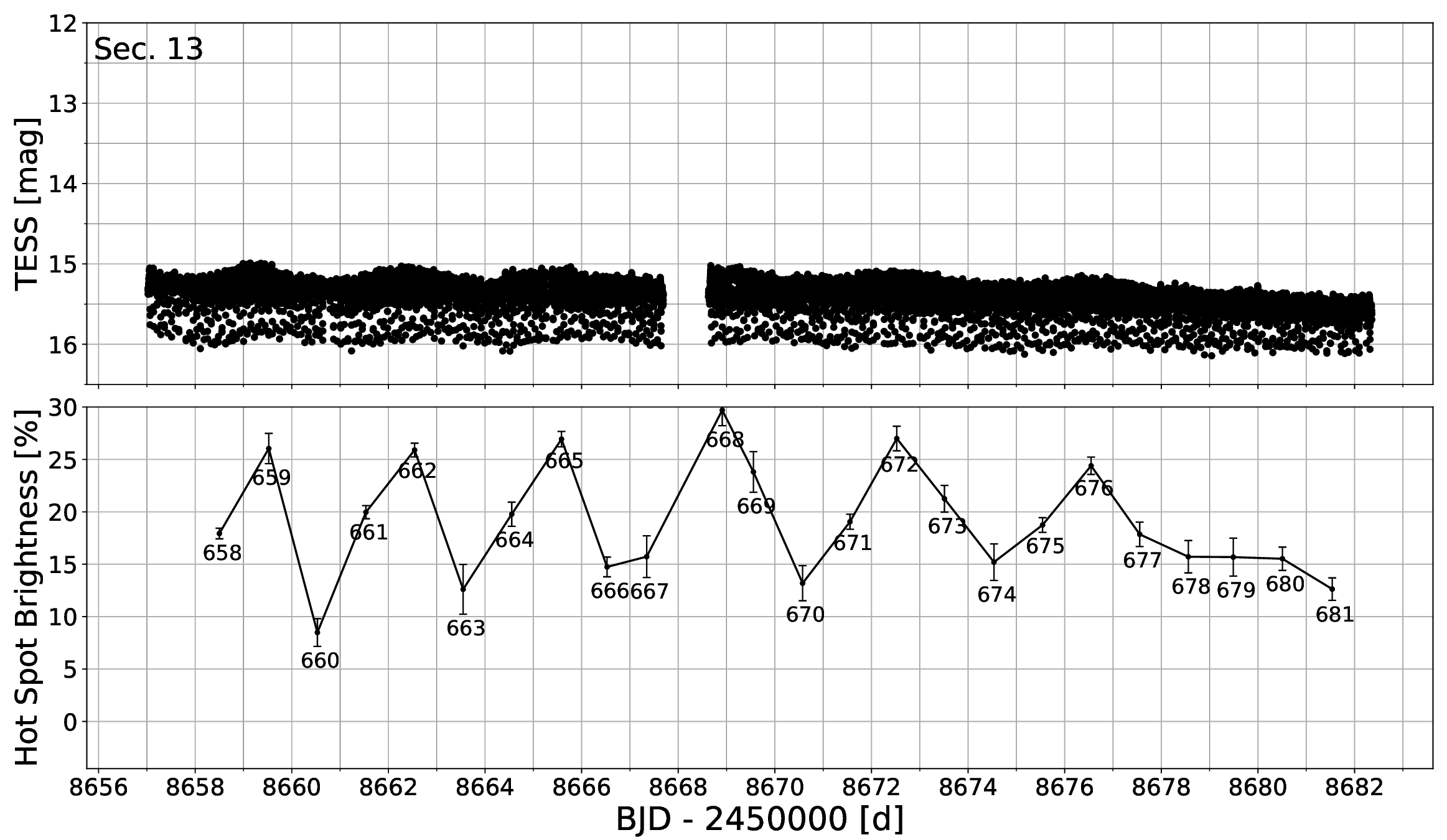}
\caption{TESS sector 13 light curve (top panel) and the corresponding daily hot spot brightness percentage (bottom panel).}
\end{figure}

\begin{figure}[!ht]
\centering
\includegraphics[width=0.95\textwidth]{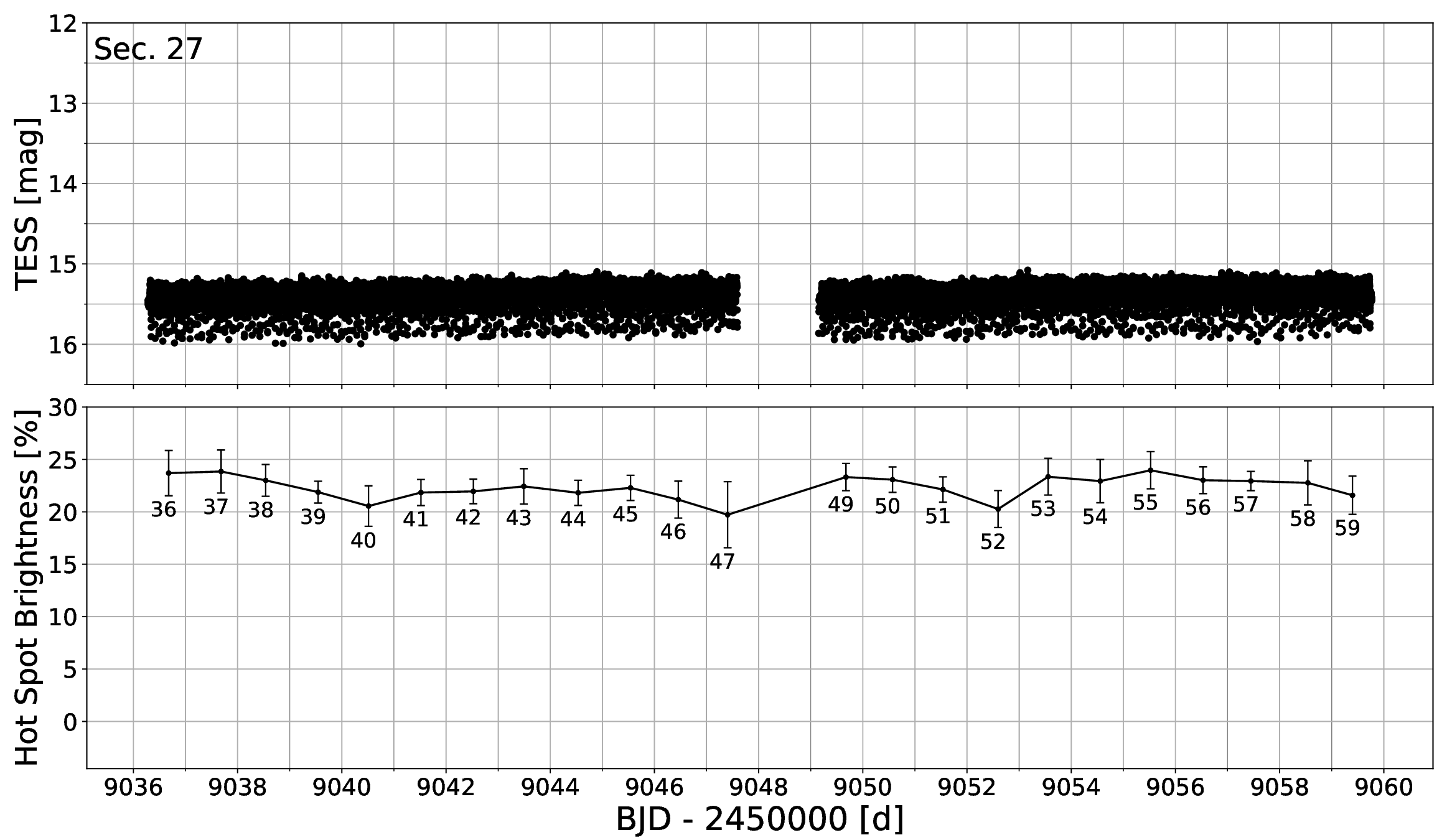}
\caption{TESS sector 27 light curve (top panel) and the corresponding daily hot spot brightness percentage (bottom panel).}
\end{figure}

\begin{figure}[!ht]
\centering
\includegraphics[width=0.95\textwidth]{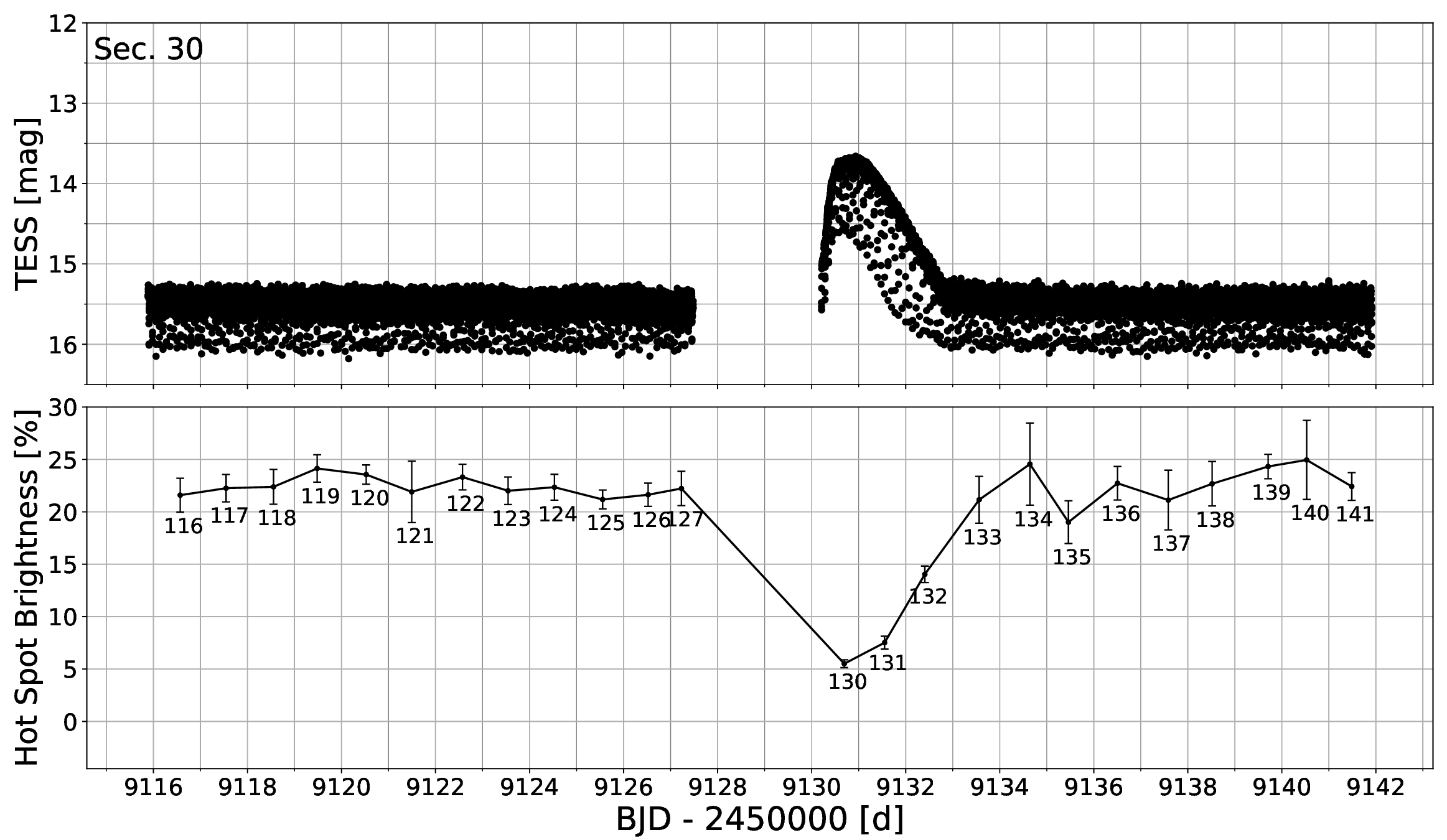}
\caption{TESS sector 30 light curve (top panel) and the corresponding daily hot spot brightness percentage (bottom panel).}
\end{figure}

\begin{figure}[!ht]
\centering
\includegraphics[width=0.95\textwidth]{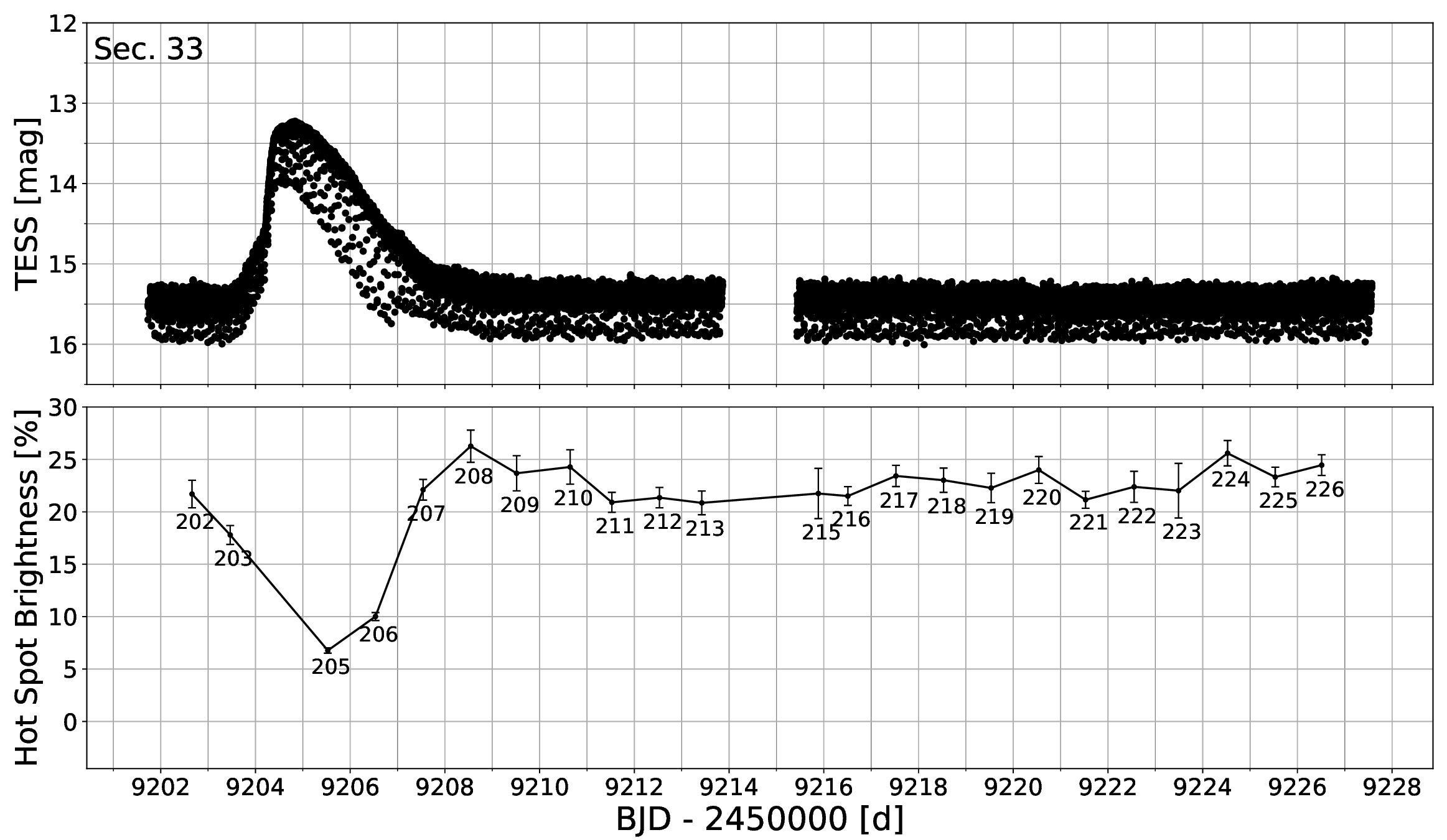}
\caption{TESS sector 33 light curve (top panel) and the corresponding daily hot spot brightness percentage (bottom panel).}
\end{figure}

\begin{figure}[!ht]
\centering
\includegraphics[width=0.95\textwidth]{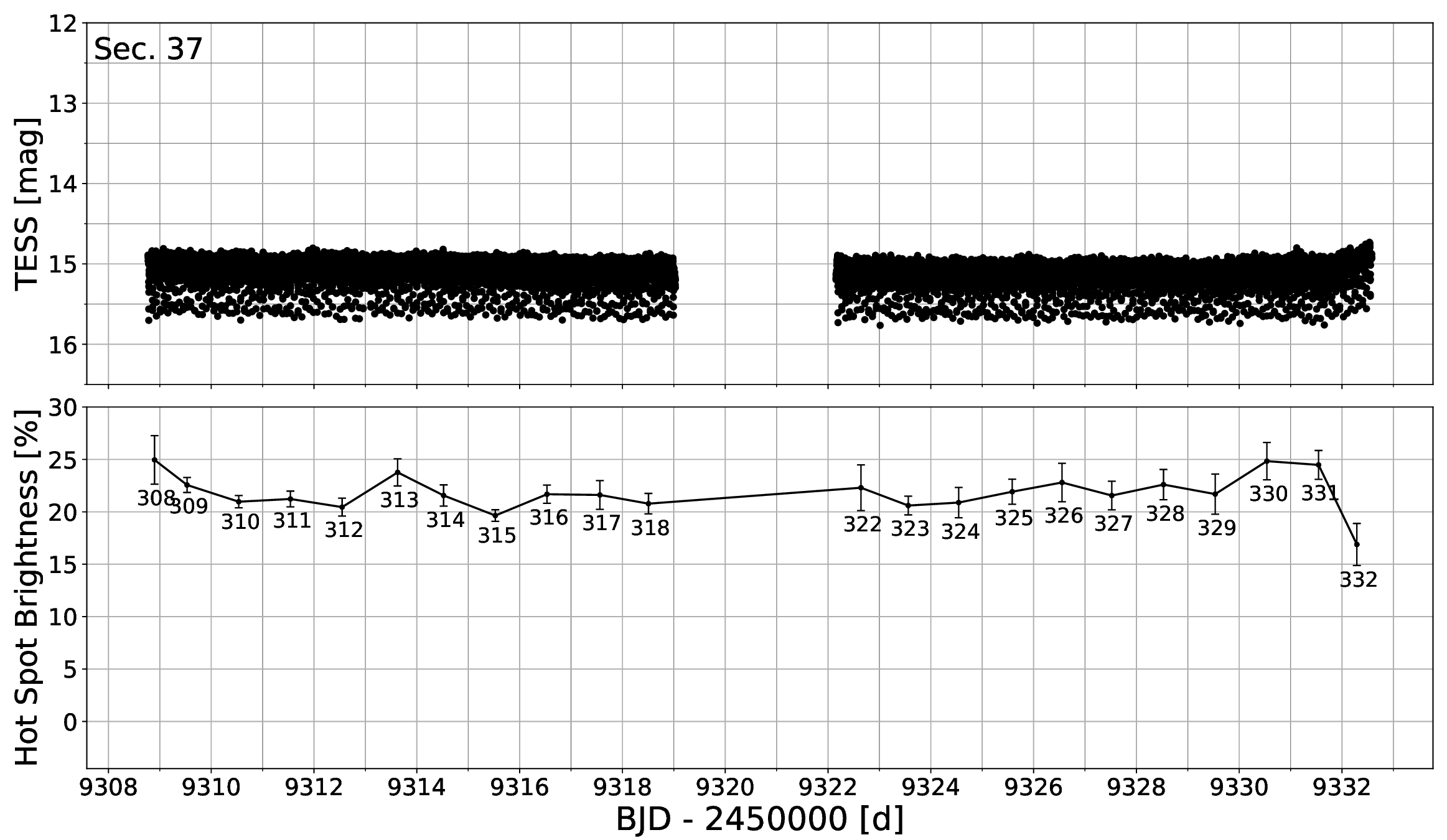}
\caption{TESS sector 37 light curve (top panel) and the corresponding daily hot spot brightness percentage (bottom panel).}
\end{figure}

\begin{figure}[!ht]
\centering
\includegraphics[width=0.95\textwidth]{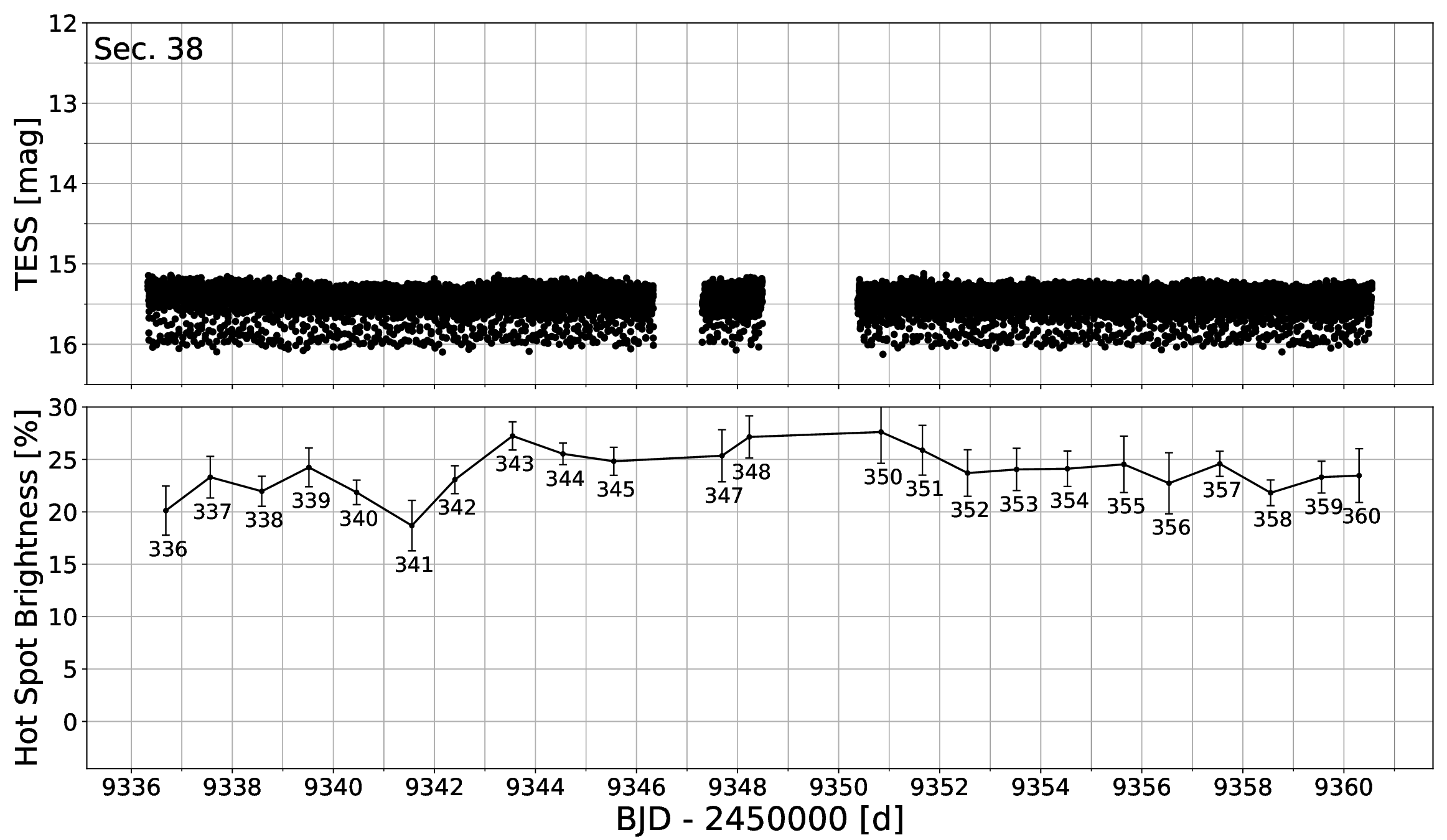}
\caption{TESS sector 38 light curve (top panel) and the corresponding daily hot spot brightness percentage (bottom panel).}
\end{figure}

\begin{figure}[!ht]
\centering
\includegraphics[width=0.95\textwidth]{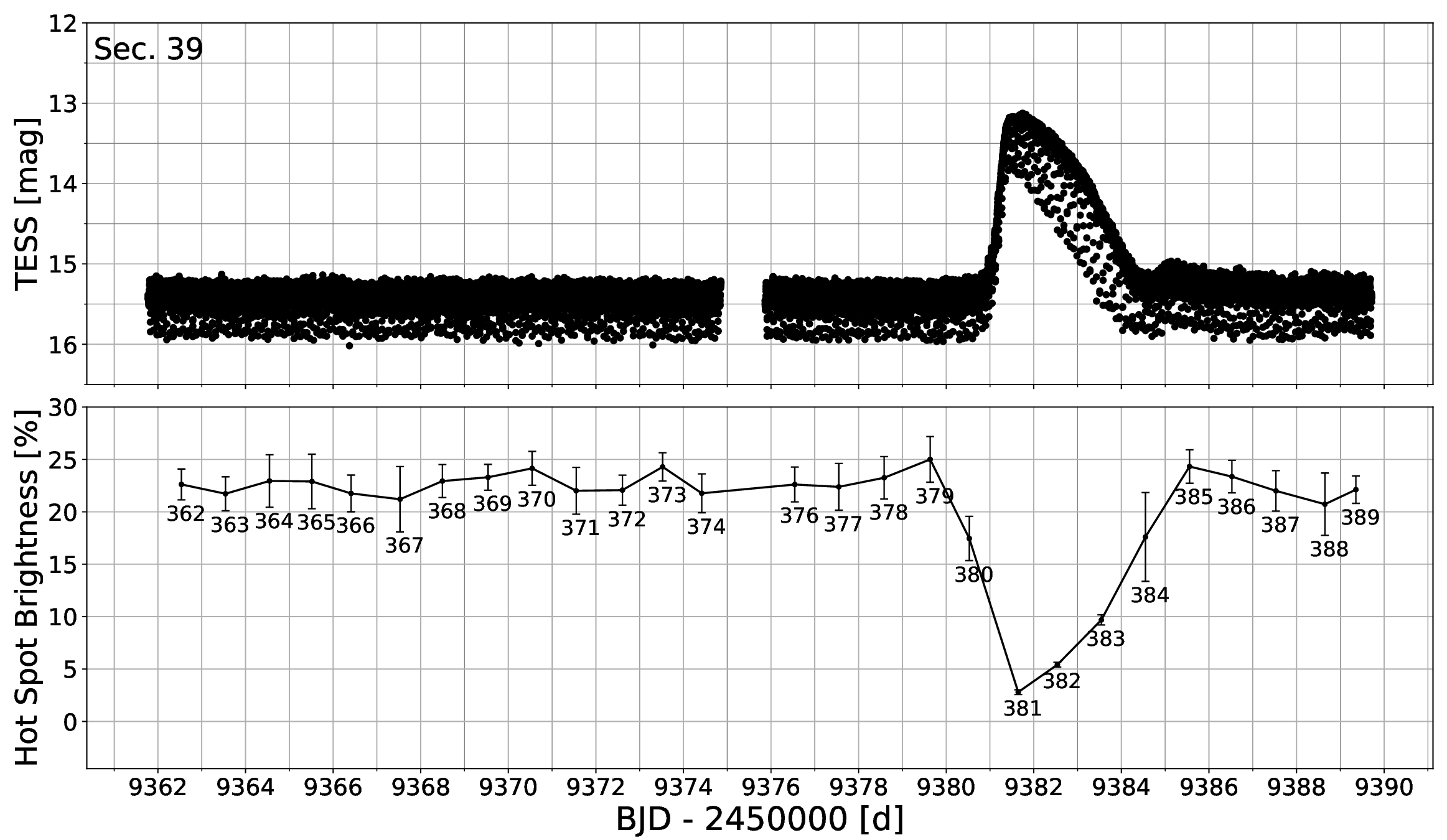}
\caption{TESS sector 39 light curve (top panel) and the corresponding daily hot spot brightness percentage (bottom panel).}
\end{figure}

\begin{figure}[!ht]
\centering
\includegraphics[width=0.95\textwidth]{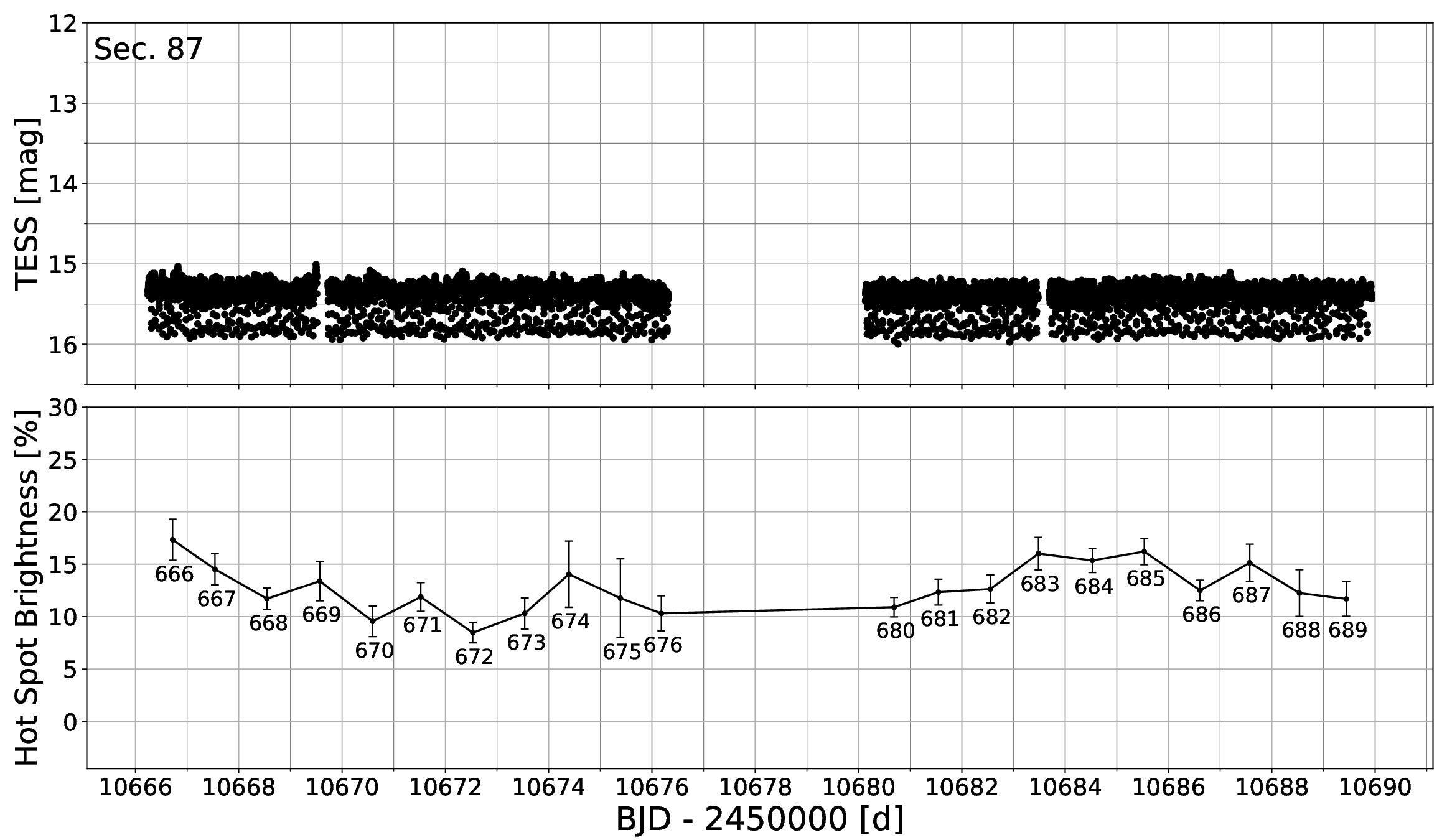}
\caption{TESS sector 87 light curve (top panel) and the corresponding daily hot spot brightness percentage (bottom panel).}
\end{figure}

\begin{figure}[!ht]
\centering
\includegraphics[width=0.95\textwidth]{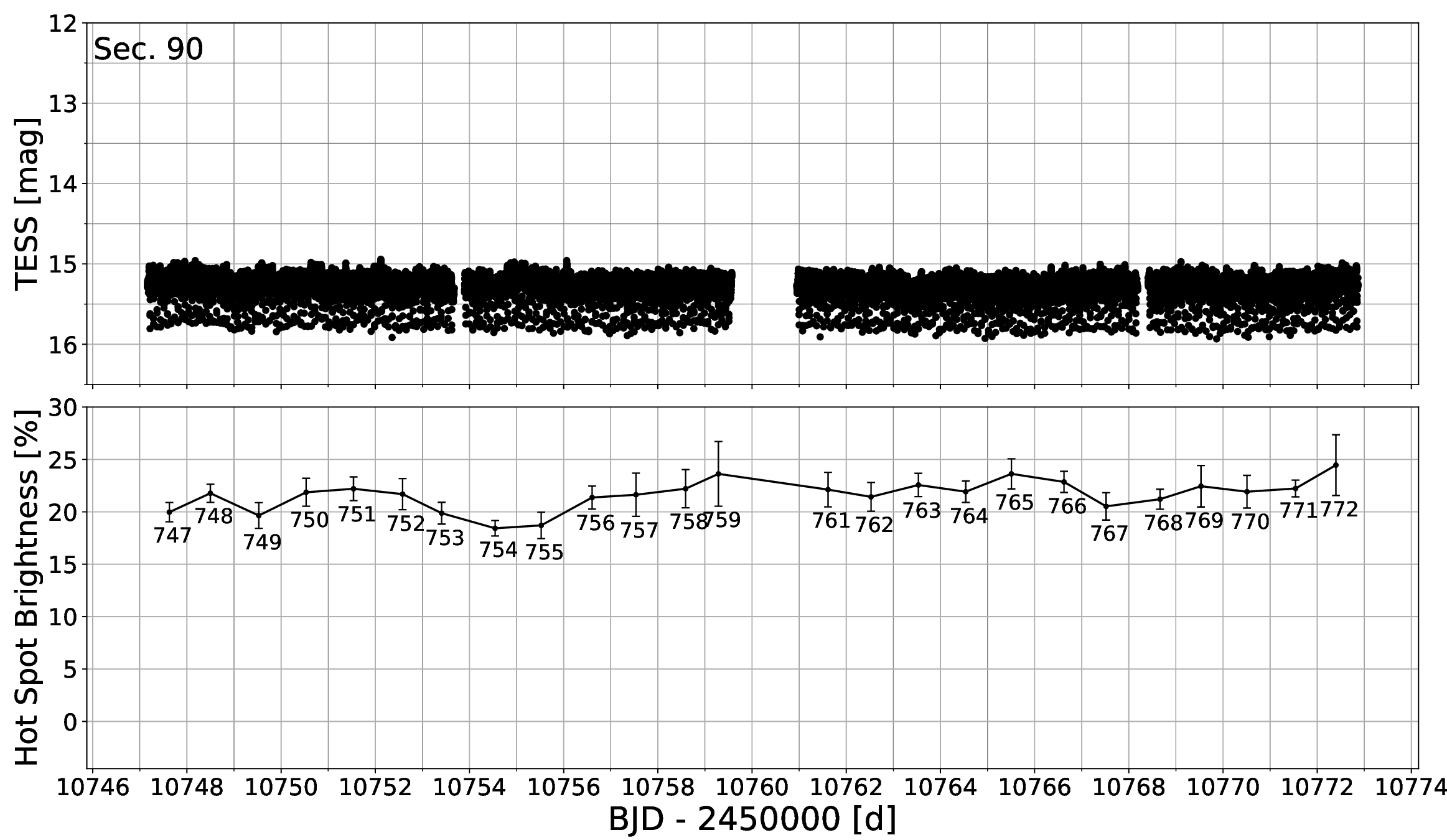}
\caption{TESS sector 90 light curve (top panel) and the corresponding daily hot spot brightness percentage (bottom panel).}
\end{figure}

\begin{figure}[!ht]
\centering
\includegraphics[width=0.95\textwidth]{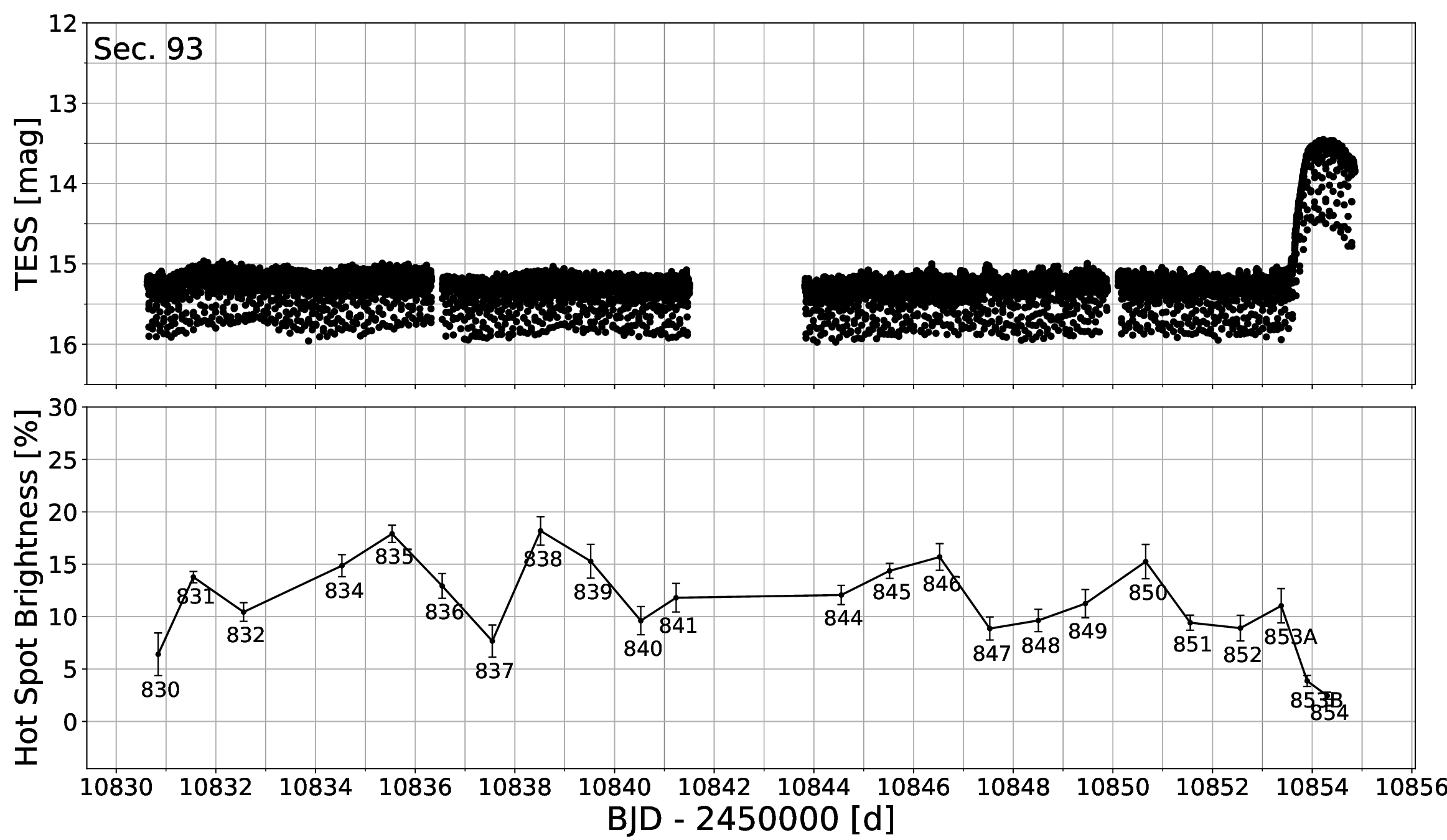}
\caption{TESS sector 93 light curve (top panel) and the corresponding daily hot spot brightness percentage (bottom panel).}
\end{figure}

\begin{figure}[!ht]
\centering
\includegraphics[width=0.95\textwidth]{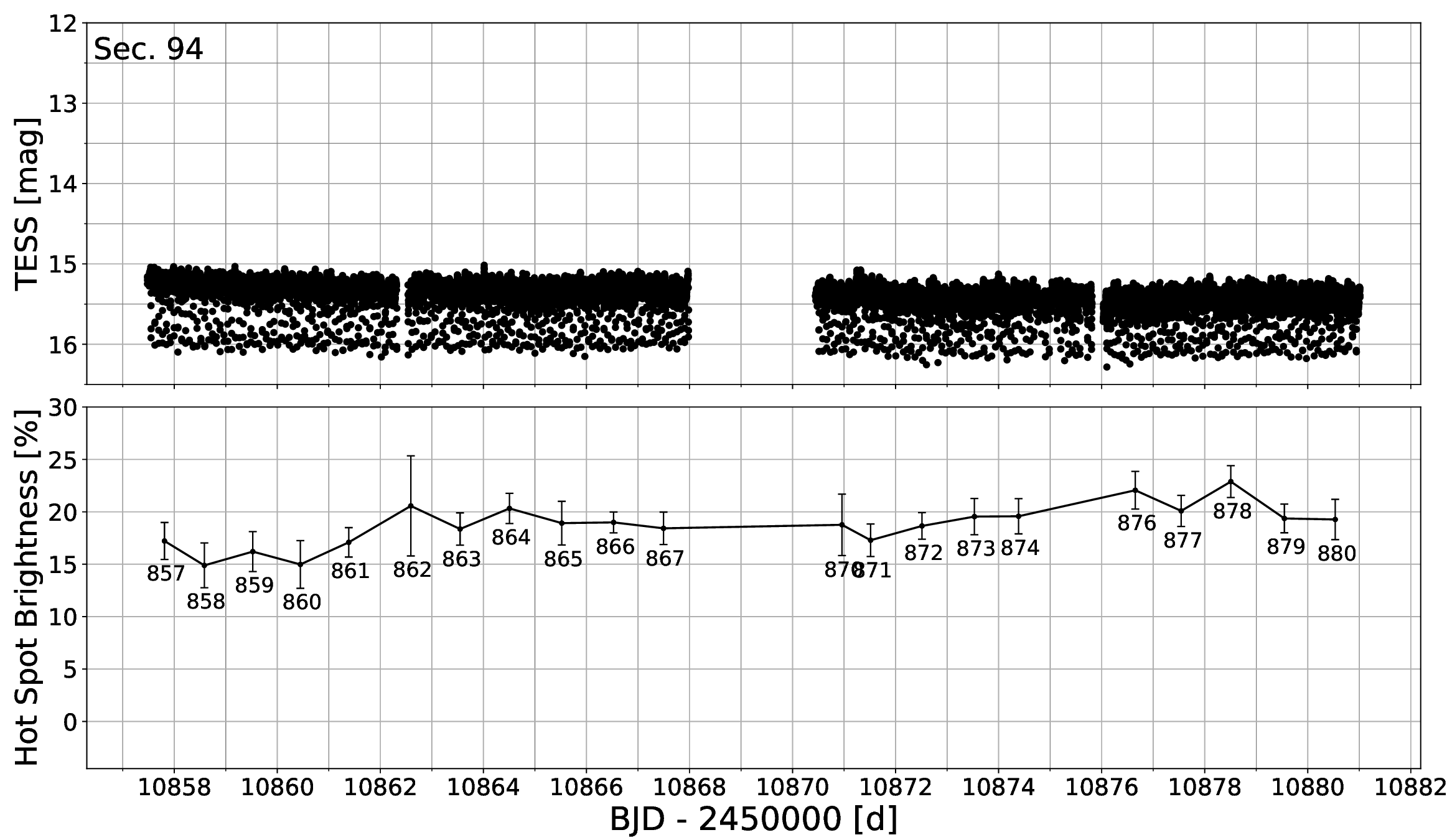}
\caption{TESS sector 94 light curve (top panel) and the corresponding daily hot spot brightness percentage (bottom panel).}
\end{figure}

\begin{figure}[!ht]
\centering
\includegraphics[width=0.95\textwidth]{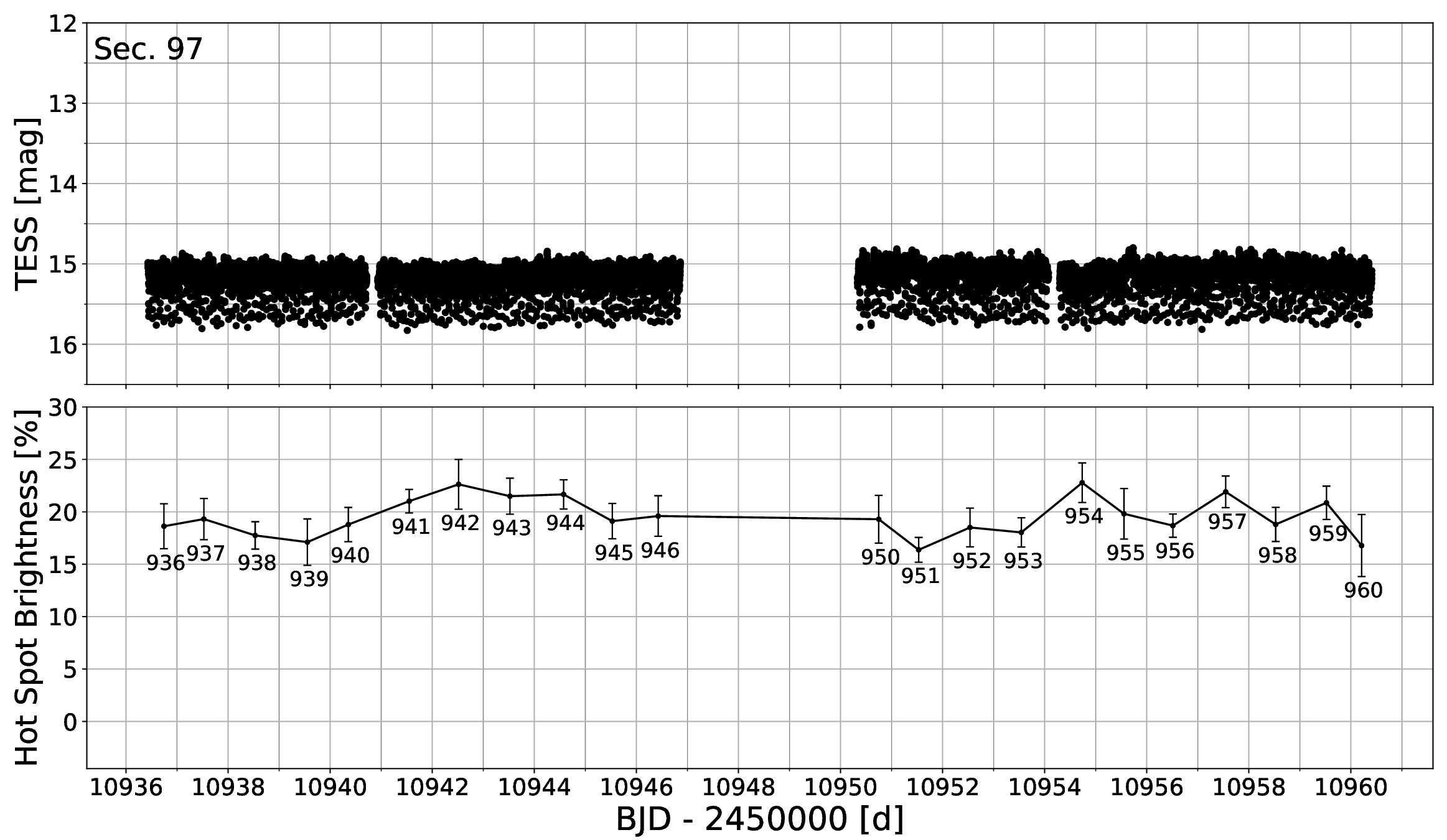}
\includegraphics[width=0.95\textwidth]{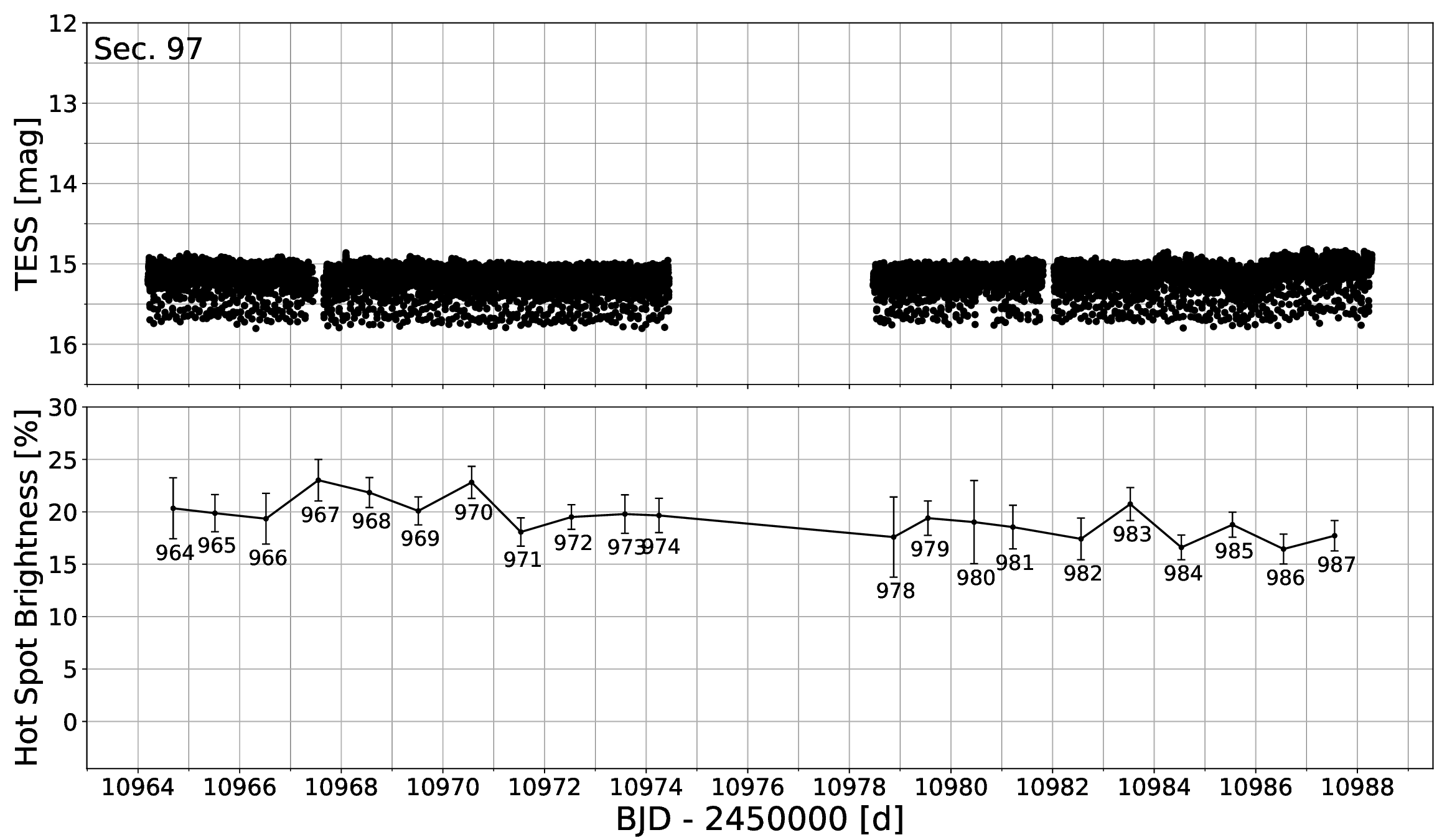}
\caption{TESS sector 97 light curve (top panels) and the corresponding daily hot spot brightness percentage (bottom panels).}
\end{figure}

\newpage

\begin{table*}[!ht]
\label{Table2}
 \centering
 \begin{small}
  \caption{Z Cha hot spot parameters for TESS sector 3.}
\bigskip
\begin{tabular}{|l|c|c|c|c|c|c|c|}
\hline
No. of & No. of  & Hot spot & Phase of hot spot & \multicolumn{4}{|c|}{Phases of contact}\\
\cline{5-8}
eclipse & eclipses & amplitude & max brightness & & & &\\
group & & $A_{s,max} [\%]$ & $\phi_{max}$ & $\phi_1$ & $\phi_2$ & $\phi_3$ & $\phi_4$\\
\hline                
3\_386 & 8 & 21.50(1.22) & -0.1130(110) & -0.047(3) & -0.016(2) & 0.060(50) & 0.090(10) \\
3\_387 & 14 & 20.60(1.3) & -0.1210(170) & -0.046(3) & -0.021(6) & 0.051(4) & 0.082(5) \\
3\_388 & 13 & 21.60(1.94) & -0.1060(150) & -0.050(2) & -0.022(4) & 0.059(3) & 0.080(3) \\
3\_389 & 14 & 21.10(1.02) & -0.1230(170) & -0.048(4) & -0.018(2) & 0.055(3) & 0.090(10) \\
3\_390 & 10 & 19.70(1.33) & -0.1130(110) & -0.050(5) & -0.018(4) & 0.061(3) & 0.092(2) \\
3\_391 & 11 & 20.60(1.64) & -0.1050(160) & -0.047(5) & -0.018(6) & 0.054(4) & 0.086(5) \\
3\_392B & 2 & 11.70(4.79) & -0.2400(900) & -0.038(3) & -0.013(3) & 0.043(2) & 0.059(3) \\
3\_392A & 8 & 15.50(0.78) & -0.1440(170) & -0.038(4) & -0.013(3) & 0.045(4) & 0.080(10) \\
3\_399A & 5 & 20.60(0.2) & -0.2275(18) & -0.100(10) & -0.030(10) & 0.100(5) & 0.120(5) \\
3\_401A & 3 & 11.82(0.31) & -0.0178(25) & -0.060(4) & -0.014(4) & 0.072(3) & 0.120(10) \\
3\_401B & 5 & 18.00(0.28) & -0.2319(33) & -0.060(10) & -0.010(10) & 0.060(20) & 0.100(15) \\
3\_403B & 6 & 15.99(0.36) & -0.0151(15) & -0.052(3) & -0.024(2) & 0.056(3) & 0.097(3) \\
3\_403A & 5 & 9.27(0.31) & -0.0580(30) & -0.052(4) & -0.011(4) & 0.058(4) & 0.115(12) \\
3\_405A & 8 & 14.80(0.47) & -0.0350(30) & -0.059(4) & -0.023(4) & 0.064(3) & 0.120(10) \\
\hline            
\end{tabular}
 \end{small}
\end{table*}  

\begin{table*}[!ht]
\label{Table3}
 \centering
 \begin{small}
  \caption{Z Cha hot spot parameters for TESS sector 6.}
\bigskip
\begin{tabular}{|l|c|c|c|c|c|c|c|}
\hline
No. of & No. of  & Hot spot & Phase of hot spot & \multicolumn{4}{|c|}{Phases of contact}\\
\cline{5-8}
eclipse & eclipses & amplitude & max brightness & & & &\\
group & & $A_{s,max} [\%]$ & $\phi_{max}$ & $\phi_1$ & $\phi_2$ & $\phi_3$ & $\phi_4$\\
\hline            
6\_468 & 9 & 22.40(1.38) & -0.1120(120) & -0.050(3) & -0.030(10) & 0.054(4) & 0.077(4) \\
6\_469 & 14 & 22.10(1.32) & -0.1140(160) & -0.049(3) & -0.015(3) & 0.054(2) & 0.085(5) \\
6\_470 & 12 & 23.00(2.43) & -0.1170(250) & -0.046(5) & -0.025(3) & 0.053(2) & 0.082(5) \\
6\_471 & 6 & 24.50(1.77) & -0.1020(140) & -0.049(5) & -0.020(5) & 0.053(5) & 0.078(4) \\
6\_472 & 14 & 21.80(1.58) & -0.1030(230) & -0.050(5) & -0.016(4) & 0.055(4) & 0.076(4) \\
6\_473 & 13 & 22.10(1.58) & -0.0980(210) & -0.050(5) & -0.017(6) & 0.054(4) & 0.077(3) \\
6\_474 & 11 & 20.30(1.27) & -0.0950(140) & -0.050(5) & -0.024(4) & 0.055(3) & 0.073(4) \\
6\_475 & 13 & 21.70(1.99) & -0.1120(250) & -0.045(3) & -0.022(5) & 0.049(5) & 0.077(5) \\
6\_476 & 12 & 21.30(1.45) & -0.1260(170) & -0.048(3) & -0.023(3) & 0.054(4) & 0.074(5) \\
6\_478 & 8 & 24.00(1.24) & -0.1180(180) & -0.048(4) & -0.030(10) & 0.055(3) & 0.080(3) \\
6\_479 & 14 & 22.90(1.35) & -0.1200(200) & -0.047(3) & -0.024(3) & 0.052(6) & 0.070(5) \\
6\_480 & 10 & 22.00(0.89) & -0.1400(220) & -0.046(5) & -0.020(3) & 0.052(3) & 0.072(5) \\
6\_481 & 12 & 23.50(2.46) & -0.0990(330) & -0.046(3) & -0.019(4) & 0.048(3) & 0.075(4) \\
6\_482A & 10 & 16.95(0.51) & -0.1720(160) & -0.049(5) & -0.010(4) & 0.062(7) & 0.091(6) \\
6\_482B & 3 & 9.60(0.88) & -0.1270(220) & -0.050(10) & -0.014(8) & 0.059(7) & 0.096(3) \\
6\_483 & 13 & 2.93(0.18) & -0.0610(80) & -0.036(8) & -0.012(4) & 0.046(7) & 0.078(3) \\
6\_484 & 14 & 7.47(0.3) & -0.0410(30) & -0.046(4) & -0.009(5) & 0.060(10) & 0.105(5) \\
6\_485 & 13 & 20.20(1.15) & -0.0930(110) & -0.048(3) & -0.025(4) & 0.060(6) & 0.095(5) \\
6\_486 & 14 & 21.80(1.16) & -0.0900(100) & -0.054(3) & -0.026(5) & 0.060(5) & 0.090(5) \\
6\_487 & 13 & 20.30(1.04) & -0.1000(100) & -0.044(7) & -0.030(10) & 0.065(7) & 0.096(4) \\
6\_488 & 14 & 21.70(1.54) & -0.0850(160) & -0.044(4) & -0.025(5) & 0.057(7) & 0.098(6) \\
6\_489 & 10 & 19.50(1.81) & -0.0870(120) & -0.050(2) & -0.023(5) & 0.057(5) & 0.097(6) \\
\hline            
\end{tabular}
 \end{small}
\end{table*}  

\begin{table*}[!ht]
\label{Table4}
 \centering
 \begin{small}
  \caption{Z Cha hot spot parameters for TESS sector 10.} 
\bigskip
\begin{tabular}{|l|c|c|c|c|c|c|c|}
\hline
No. of & No. of  & Hot spot & Phase of hot spot & \multicolumn{4}{|c|}{Phases of contact}\\
\cline{5-8}
eclipse & eclipses & amplitude & max brightness & & & &\\
group & & $A_{s,max} [\%]$ & $\phi_{max}$ & $\phi_1$ & $\phi_2$ & $\phi_3$ & $\phi_4$\\
\hline          
10\_571 & 7 & 21.80(2.49) & -0.0800(300) & -0.054(6) & -0.021(5) & 0.062(4) & 0.097(5) \\
10\_572 & 13 & 20.50(5.67) & -0.0700(700) & -0.052(6) & -0.021(5) & 0.061(5) & 0.103(5) \\
10\_573 & 14 & 24.80(3.0) & -0.0850(310) & -0.051(6) & -0.020(4) & 0.059(5) & 0.097(5) \\
10\_574 & 10 & 22.70(1.29) & -0.0740(90) & -0.050(5) & -0.020(3) & 0.061(5) & 0.098(4) \\
10\_575 & 10 & 23.50(1.33) & -0.0700(100) & -0.043(5) & -0.005(4) & 0.070(3) & 0.097(7) \\
10\_576 & 14 & 20.20(2.27) & -0.0750(210) & -0.052(3) & -0.020(3) & 0.060(5) & 0.094(5) \\
10\_577 & 13 & 21.40(0.92) & -0.0980(130) & -0.051(5) & -0.020(4) & 0.062(4) & 0.092(6) \\
10\_578 & 14 & 19.80(1.59) & -0.0860(210) & -0.050(4) & -0.022(6) & 0.057(5) & 0.094(5) \\
10\_579 & 13 & 20.70(1.06) & -0.0770(70) & -0.049(4) & -0.015(4) & 0.061(5) & 0.087(8) \\
10\_580 & 13 & 21.00(1.09) & -0.0750(70) & -0.048(5) & -0.015(3) & 0.059(5) & 0.097(5) \\
10\_581 & 10 & 19.40(1.37) & -0.0810(130) & -0.045(4) & -0.018(3) & 0.054(5) & 0.089(5) \\
10\_585 & 3 & 18.40(2.06) & -0.0870(310) & -0.049(5) & -0.018(4) & 0.059(7) & 0.110(10) \\
10\_586 & 13 & 23.90(1.14) & -0.0820(90) & -0.049(4) & -0.015(6) & 0.060(5) & 0.086(5) \\
10\_587 & 12 & 23.60(2.18) & -0.0760(210) & -0.048(4) & -0.015(4) & 0.059(5) & 0.083(5) \\
10\_588 & 12 & 20.40(1.35) & -0.1060(180) & -0.048(3) & -0.023(6) & 0.053(6) & 0.085(7) \\
10\_589 & 12 & 20.30(0.95) & -0.1120(130) & -0.053(5) & -0.020(10) & 0.066(6) & 0.088(5) \\
10\_590 & 14 & 21.70(1.01) & -0.0900(80) & -0.048(4) & -0.018(6) & 0.059(5) & 0.085(5) \\
10\_591 & 13 & 21.30(1.13) & -0.0820(70) & -0.048(6) & -0.025(3) & 0.059(4) & 0.085(5) \\
10\_592 & 8 & 23.40(1.88) & -0.0820(130) & -0.048(4) & -0.021(5) & 0.059(5) & 0.085(4) \\
10\_593 & 13 & 20.50(3.63) & -0.0880(310) & -0.043(4) & -0.021(6) & 0.061(4) & 0.079(4) \\
10\_594 & 13 & 23.30(1.26) & -0.0970(120) & -0.051(5) & -0.022(4) & 0.058(5) & 0.080(5) \\
10\_595 & 9 & 22.60(1.23) & -0.0890(120) & -0.048(4) & -0.020(4) & 0.057(5) & 0.082(6) \\
\hline            
\end{tabular}
 \end{small}
\end{table*}  

\begin{table*}[!ht]
\label{Table5}
 \centering
 \begin{small}
  \caption{Z Cha hot spot parameters for TESS sector 11.} 
\bigskip
\begin{tabular}{|l|c|c|c|c|c|c|c|}
\hline
No. of & No. of  & Hot spot & Phase of hot spot & \multicolumn{4}{|c|}{Phases of contact}\\
\cline{5-8}
eclipse & eclipses & amplitude & max brightness & & & &\\
group & & $A_{s,max} [\%]$ & $\phi_{max}$ & $\phi_1$ & $\phi_2$ & $\phi_3$ & $\phi_4$\\
\hline           
11\_601 & 7 & 23.40(1.54) & -0.1030(180) & -0.050(6) & -0.011(7) & 0.057(4) & 0.083(5) \\
11\_602 & 14 & 24.30(3.38) & -0.0900(400) & -0.051(4) & -0.014(3) & 0.059(4) & 0.077(3) \\
11\_603 & 13 & 24.80(1.12) & -0.1000(100) & -0.049(4) & -0.016(5) & 0.060(4) & 0.079(3) \\
11\_604 & 11 & 24.90(1.4) & -0.0900(100) & -0.049(3) & -0.012(3) & 0.054(4) & 0.079(3) \\
11\_605 & 13 & 22.30(0.94) & -0.0890(80) & -0.047(3) & -0.010(3) & 0.057(4) & 0.089(4) \\
11\_606 & 13 & 22.00(1.42) & -0.1040(120) & -0.052(3) & -0.012(3) & 0.056(3) & 0.085(3) \\
11\_607 & 14 & 23.90(1.38) & -0.0890(160) & -0.051(3) & -0.010(3) & 0.055(3) & 0.082(4) \\
11\_608 & 13 & 24.40(1.15) & -0.0830(80) & -0.041(4) & -0.015(5) & 0.052(5) & 0.082(3) \\
11\_609 & 9 & 25.00(1.29) & -0.0810(80) & -0.046(3) & -0.018(3) & 0.052(3) & 0.085(3) \\
11\_616 & 11 & 22.40(1.33) & -0.1000(140) & -0.050(3) & -0.012(2) & 0.057(3) & 0.078(4) \\
11\_617 & 13 & 25.60(1.58) & -0.0900(100) & -0.047(4) & -0.010(4) & 0.058(3) & 0.079(5) \\
11\_618 & 14 & 23.80(1.93) & -0.1000(180) & -0.052(3) & -0.011(3) & 0.055(4) & 0.079(4) \\
11\_619 & 13 & 22.30(1.1) & -0.0990(140) & -0.045(3) & -0.012(3) & 0.060(3) & 0.083(3) \\
11\_620 & 13 & 23.10(1.52) & -0.0850(140) & -0.049(3) & -0.010(3) & 0.058(4) & 0.086(3) \\
11\_621 & 14 & 25.20(1.42) & -0.0920(120) & -0.049(4) & -0.013(3) & 0.054(3) & 0.081(3) \\
11\_622 & 12 & 23.70(1.23) & -0.0930(120) & -0.051(3) & -0.012(2) & 0.058(3) & 0.081(5) \\
11\_623 & 11 & 23.00(1.71) & -0.0990(140) & -0.055(4) & -0.011(2) & 0.060(3) & 0.085(5) \\
\hline            
\end{tabular}
 \end{small}
\end{table*} 

\begin{table*}[!ht]
\label{Table6}
 \centering
 \begin{small}
  \caption{Z Cha hot spot parameters for TESS sector 12.} 
\bigskip
\begin{tabular}{|l|c|c|c|c|c|c|c|}
\hline
No. of & No. of  & Hot spot & Phase of hot spot & \multicolumn{4}{|c|}{Phases of contact}\\
\cline{5-8}
eclipse & eclipses & amplitude & max brightness & & & &\\
group & & $A_{s,max} [\%]$ & $\phi_{max}$ & $\phi_1$ & $\phi_2$ & $\phi_3$ & $\phi_4$\\
\hline            
12\_629 & 13 & 21.30(1.33) & -0.1030(180) & -0.055(4) & -0.010(2) & 0.061(2) & 0.080(3) \\
12\_630 & 14 & 20.20(3.09) & -0.0980(350) & -0.052(4) & -0.010(3) & 0.059(3) & 0.083(3) \\
12\_631 & 13 & 20.70(1.42) & -0.0940(250) & -0.050(3) & -0.011(2) & 0.057(3) & 0.083(3) \\
12\_632 & 10 & 19.50(0.95) & -0.0900(120) & -0.039(3) & -0.015(5) & 0.063(3) & 0.086(3) \\
12\_633 & 14 & 19.20(0.86) & -0.1030(90) & -0.042(3) & -0.020(3) & 0.056(3) & 0.077(3) \\
12\_634 & 13 & 19.70(0.67) & -0.0940(70) & -0.044(2) & -0.018(2) & 0.057(4) & 0.078(3) \\
12\_635A & 8 & 20.00(1.43) & -0.0890(170) & -0.046(4) & -0.019(3) & 0.054(4) & 0.081(4) \\
12\_635B & 2 & 2.80(4.54) & -0.0500(1100) & -0.033(4) & -0.017(3) & 0.055(7) & 0.085(8) \\
12\_636 & 4 & 2.90(0.27) & -0.0680(160) & -0.051(4) & -0.017(3) & 0.067(6) & 0.105(5) \\
12\_644B-645A & 5 & 9.04(0.3) & -0.0280(26) & -0.062(4) & -0.017(3) & 0.073(5) & 0.102(5) \\
12\_644A & 5 & 15.22(0.34) & -0.0276(18) & -0.055(3) & -0.015(4) & 0.079(3) & 0.126(4) \\
12\_646 & 4 & 13.04(0.43) & -0.0410(30) & -0.061(4) & -0.019(3) & 0.077(5) & 0.140(5) \\
12\_647 & 12 & 7.00(0.26) & -0.0574(46) & -0.051(2) & -0.021(5) & 0.061(2) & 0.085(3) \\
12\_648 & 4 & 7.56(0.34) & -0.0530(60) & -0.040(3) & -0.020(5) & 0.084(3) & 0.130(3) \\
12\_649 & 7 & 14.25(0.53) & -0.0225(26) & -0.071(3) & -0.020(2) & 0.077(2) & 0.111(4) \\
12\_650 & 4 & 14.30(0.57) & -0.1480(180) & -0.044(3) & -0.020(3) & 0.059(5) & 0.093(4) \\
12\_651A & 10 & 28.20(1.51) & -0.0890(160) & -0.060(3) & -0.022(2) & 0.065(3) & 0.095(3) \\
12\_651B & 2 & 12.70(1.34) & -0.0150(90) & -0.044(3) & -0.020(2) & 0.055(3) & 0.088(4) \\
12\_652 & 8 & 6.50(0.92) & -0.0110(140) & -0.047(2) & -0.023(3) & 0.053(2) & 0.073(3) \\
\hline            
\end{tabular}
 \end{small}
\end{table*} 

\begin{table*}[!ht]
\label{Table7}
 \centering
 \begin{small}
  \caption{Z Cha hot spot parameters for TESS sector 13.}
\bigskip
\begin{tabular}{|l|c|c|c|c|c|c|c|}
\hline
No. of & No. of  & Hot spot & Phase of hot spot & \multicolumn{4}{|c|}{Phases of contact}\\
\cline{5-8}
eclipse & eclipses & amplitude & max brightness & & & &\\
group & & $A_{s,max} [\%]$ & $\phi_{max}$ & $\phi_1$ & $\phi_2$ & $\phi_3$ & $\phi_4$\\
\hline              
13\_658 & 12 & 17.93(0.51) & -0.1500(130) & -0.048(3) & -0.019(3) & 0.060(4) & 0.088(4) \\
13\_659 & 14 & 26.00(1.44) & -0.1180(150) & -0.050(4) & -0.013(3) & 0.054(3) & 0.077(6) \\
13\_660 & 13 & 8.50(1.32) & -0.0700(360) & -0.053(3) & -0.022(2) & 0.055(3) & 0.083(4) \\
13\_661 & 14 & 19.97(0.63) & -0.1200(80) & -0.044(3) & -0.025(3) & 0.057(3) & 0.078(5) \\
13\_662 & 13 & 25.90(0.66) & -0.1120(60) & -0.047(4) & -0.011(2) & 0.057(3) & 0.079(4) \\
13\_663 & 13 & 12.60(2.38) & -0.0680(330) & -0.047(3) & -0.011(3) & 0.053(3) & 0.082(4) \\
13\_664 & 13 & 19.80(1.15) & -0.1000(100) & -0.048(3) & -0.009(3) & 0.056(4) & 0.103(7) \\
13\_665 & 10 & 26.90(0.74) & -0.1470(90) & -0.053(3) & -0.008(2) & 0.061(3) & 0.083(4) \\
13\_666 & 14 & 14.70(0.94) & -0.1090(140) & -0.047(3) & -0.015(2) & 0.054(3) & 0.077(3) \\
13\_667 & 8 & 15.70(1.99) & -0.0620(150) & -0.051(2) & -0.016(2) & 0.053(3) & 0.100(4) \\
13\_668 & 4 & 29.70(1.48) & -0.1310(130) & -0.046(3) & -0.016(3) & 0.058(3) & 0.078(4) \\
13\_669 & 10 & 23.80(1.94) & -0.1190(150) & -0.046(3) & -0.023(4) & 0.050(3) & 0.073(4) \\
13\_670 & 13 & 13.20(1.67) & -0.1030(410) & -0.047(2) & -0.024(2) & 0.051(3) & 0.086(3) \\
13\_671 & 13 & 19.06(0.72) & -0.1210(110) & -0.045(2) & -0.023(2) & 0.052(3) & 0.071(4) \\
13\_672 & 13 & 27.00(1.17) & -0.1270(170) & -0.047(2) & -0.011(3) & 0.054(3) & 0.084(5) \\
13\_673 & 13 & 21.20(1.27) & -0.1000(200) & -0.045(2) & -0.022(2) & 0.049(2) & 0.065(2) \\
13\_674 & 13 & 15.20(1.74) & -0.0980(240) & -0.044(2) & -0.015(3) & 0.050(3) & 0.090(5) \\
13\_675 & 14 & 18.74(0.7) & -0.1230(110) & -0.048(3) & -0.015(3) & 0.058(5) & 0.087(5) \\
13\_676 & 13 & 24.40(0.83) & -0.1360(110) & -0.045(2) & -0.023(3) & 0.056(3) & 0.068(3) \\
13\_677 & 14 & 17.90(1.17) & -0.1050(130) & -0.053(3) & -0.015(4) & 0.058(2) & 0.076(3) \\
13\_678 & 13 & 15.70(1.54) & -0.0740(360) & -0.045(3) & -0.023(2) & 0.049(2) & 0.073(3) \\
13\_679 & 10 & 15.70(1.81) & -0.1300(230) & -0.047(2) & -0.021(2) & 0.052(4) & 0.072(5) \\
13\_680 & 13 & 15.50(1.11) & -0.1150(160) & -0.047(2) & -0.021(3) & 0.056(4) & 0.082(5) \\
13\_681 & 13 & 12.60(1.07) & -0.1100(250) & -0.052(2) & -0.019(3) & 0.057(3) & 0.075(4) \\
\hline            
\end{tabular}
 \end{small}
\end{table*} 

\begin{table*}[!ht]
\label{Table8}
 \centering
 \begin{small}
  \caption{Z Cha hot spot parameters for TESS sector 27.} 
\bigskip
\begin{tabular}{|l|c|c|c|c|c|c|c|}
\hline
No. of & No. of  & Hot spot & Phase of hot spot & \multicolumn{4}{|c|}{Phases of contact}\\
\cline{5-8}
eclipse & eclipses & amplitude & max brightness & & & &\\
group & & $A_{s,max} [\%]$ & $\phi_{max}$ & $\phi_1$ & $\phi_2$ & $\phi_3$ & $\phi_4$\\
\hline               
27\_36 & 8 & 23.70(2.16) & -0.0760(210) & -0.053(3) & -0.016(3) & 0.058(3) & 0.077(3) \\
27\_37 & 6 & 23.80(2.05) & -0.0940(130) & -0.052(3) & -0.012(4) & 0.060(3) & 0.089(4) \\
27\_38 & 13 & 23.00(1.52) & -0.1060(160) & -0.048(3) & -0.023(3) & 0.054(4) & 0.082(5) \\
27\_39 & 14 & 21.90(1.04) & -0.1080(130) & -0.048(3) & -0.024(2) & 0.056(4) & 0.081(5) \\
27\_40 & 9 & 20.60(1.93) & -0.1000(300) & -0.046(3) & -0.022(3) & 0.051(3) & 0.081(4) \\
27\_41 & 13 & 21.80(1.25) & -0.1050(130) & -0.044(2) & -0.017(3) & 0.056(5) & 0.087(5) \\
27\_42 & 14 & 21.90(1.17) & -0.1060(150) & -0.049(3) & -0.017(4) & 0.057(3) & 0.087(3) \\
27\_43 & 10 & 22.40(1.69) & -0.1050(230) & -0.053(4) & -0.017(4) & 0.063(3) & 0.085(3) \\
27\_44 & 14 & 21.80(1.2) & -0.1120(120) & -0.048(3) & -0.023(2) & 0.055(3) & 0.077(2) \\
27\_45 & 13 & 22.30(1.2) & -0.1000(100) & -0.048(2) & -0.020(3) & 0.054(3) & 0.079(5) \\
27\_46 & 11 & 21.20(1.76) & -0.1200(210) & -0.048(3) & -0.023(2) & 0.052(2) & 0.082(4) \\
27\_47 & 3 & 19.70(3.16) & -0.0900(320) & -0.054(4) & -0.023(4) & 0.059(3) & 0.082(3) \\
27\_49 & 10 & 23.30(1.3) & -0.1060(130) & -0.049(3) & -0.021(5) & 0.060(3) & 0.086(4) \\
27\_50 & 12 & 23.10(1.21) & -0.1000(150) & -0.048(3) & -0.023(3) & 0.054(3) & 0.077(3) \\
27\_51 & 14 & 22.10(1.21) & -0.1080(110) & -0.046(3) & -0.023(2) & 0.055(3) & 0.079(4) \\
27\_52 & 6 & 20.30(1.77) & -0.1290(160) & -0.046(2) & -0.020(3) & 0.053(4) & 0.085(5) \\
27\_53 & 13 & 23.30(1.75) & -0.0960(140) & -0.049(3) & -0.019(3) & 0.054(3) & 0.083(4) \\
27\_54 & 13 & 22.90(2.06) & -0.0940(220) & -0.046(3) & -0.021(2) & 0.056(3) & 0.073(3) \\
27\_55 & 13 & 24.00(1.78) & -0.0960(150) & -0.048(2) & -0.021(4) & 0.056(3) & 0.073(3) \\
27\_56 & 14 & 23.00(1.28) & -0.0990(80) & -0.048(2) & -0.020(3) & 0.053(2) & 0.077(3) \\
27\_57 & 10 & 22.90(0.91) & -0.1090(160) & -0.050(3) & -0.015(2) & 0.058(3) & 0.079(3) \\
27\_58 & 14 & 22.80(2.11) & -0.0950(240) & -0.049(3) & -0.019(3) & 0.054(3) & 0.082(3) \\
27\_59 & 9 & 21.60(1.83) & -0.1160(260) & -0.046(3) & -0.018(2) & 0.056(3) & 0.081(3) \\
\hline            
\end{tabular}
 \end{small}
\end{table*} 

\begin{table*}[!ht]
\label{Table9}
 \centering
 \begin{small}
  \caption{Z Cha hot spot parameters for TESS sector 30.}
\bigskip
\begin{tabular}{|l|c|c|c|c|c|c|c|}
\hline
No. of & No. of  & Hot spot & Phase of hot spot & \multicolumn{4}{|c|}{Phases of contact}\\
\cline{5-8}
eclipse & eclipses & amplitude & max brightness & & & &\\
group & & $A_{s,max} [\%]$ & $\phi_{max}$ & $\phi_1$ & $\phi_2$ & $\phi_3$ & $\phi_4$\\
\hline          
30\_116 & 12 & 21.60(1.62) & -0.1230(210) & -0.052(3) & -0.014(2) & 0.062(3) & 0.096(4) \\
30\_117 & 14 & 22.30(1.31) & -0.1200(130) & -0.047(3) & -0.014(2) & 0.057(3) & 0.096(5) \\
30\_118 & 12 & 22.40(1.66) & -0.1060(150) & -0.046(3) & -0.017(2) & 0.053(3) & 0.100(8) \\
30\_119 & 10 & 24.10(1.31) & -0.1110(130) & -0.046(4) & -0.019(2) & 0.055(4) & 0.075(3) \\
30\_120 & 14 & 23.60(0.92) & -0.1280(120) & -0.047(3) & -0.019(3) & 0.055(3) & 0.079(3) \\
30\_121 & 12 & 21.90(2.93) & -0.1160(210) & -0.048(3) & -0.024(3) & 0.053(3) & 0.084(3) \\
30\_122 & 11 & 23.30(1.22) & -0.1220(120) & -0.044(3) & -0.016(4) & 0.056(4) & 0.082(5) \\
30\_123 & 13 & 22.00(1.31) & -0.1140(260) & -0.047(3) & -0.024(3) & 0.054(3) & 0.083(4) \\
30\_124 & 13 & 22.30(1.23) & -0.1120(170) & -0.051(2) & -0.025(2) & 0.054(3) & 0.079(3) \\
30\_125 & 13 & 21.20(0.9) & -0.1330(150) & -0.046(2) & -0.021(2) & 0.052(3) & 0.081(3) \\
30\_126 & 13 & 21.60(1.11) & -0.1300(160) & -0.043(2) & -0.020(4) & 0.050(3) & 0.081(4) \\
30\_127 & 6 & 22.20(1.64) & -0.1100(300) & -0.050(2) & -0.020(3) & 0.055(3) & 0.088(5) \\
30\_130 & 9 & 5.50(0.37) & -0.0530(90) & -0.040(3) & -0.020(5) & 0.049(4) & 0.125(5) \\
30\_131 & 14 & 7.51(0.62) & -0.0500(100) & -0.041(3) & -0.016(4) & 0.049(3) & 0.123(5) \\
30\_132 & 9 & 14.00(0.78) & -0.0630(70) & -0.042(3) & -0.018(4) & 0.049(4) & 0.088(3) \\
30\_133 & 12 & 21.20(2.23) & -0.0850(110) & -0.050(3) & -0.017(4) & 0.060(4) & 0.101(4) \\
30\_134 & 11 & 24.60(3.92) & -0.0730(170) & -0.048(4) & -0.020(3) & 0.057(4) & 0.096(6) \\
30\_135 & 11 & 19.00(2.03) & -0.0880(110) & -0.050(3) & -0.017(4) & 0.057(4) & 0.098(6) \\
30\_136 & 11 & 22.70(1.6) & -0.0830(220) & -0.049(4) & -0.017(3) & 0.057(4) & 0.090(5) \\
30\_137 & 12 & 21.10(2.85) & -0.0850(240) & -0.053(3) & -0.017(4) & 0.058(3) & 0.102(5) \\
30\_138 & 13 & 22.70(2.12) & -0.0870(150) & -0.053(3) & -0.019(2) & 0.057(3) & 0.095(4) \\
30\_139 & 9 & 24.30(1.16) & -0.1070(120) & -0.053(4) & -0.019(4) & 0.061(3) & 0.091(5) \\
30\_140 & 13 & 24.90(3.77) & -0.0830(210) & -0.050(3) & -0.019(3) & 0.058(3) & 0.095(5) \\
30\_141 & 9 & 22.40(1.32) & -0.1100(200) & -0.048(2) & -0.021(2) & 0.054(3) & 0.090(5) \\
\hline            
\end{tabular}
 \end{small}
\end{table*}  

\begin{table*}[!ht]
\label{Table10}
 \centering
 \begin{small}
  \caption{Z Cha hot spot parameters for TESS sector 33.} 
\bigskip
\begin{tabular}{|l|c|c|c|c|c|c|c|}
\hline
No. of & No. of  & Hot spot & Phase of hot spot & \multicolumn{4}{|c|}{Phases of contact}\\
\cline{5-8}
eclipse & eclipses & amplitude & max brightness & & & &\\
group & & $A_{s,max} [\%]$ & $\phi_{max}$ & $\phi_1$ & $\phi_2$ & $\phi_3$ & $\phi_4$\\
\hline          
33\_202 & 11 & 21.70(1.31) & -0.1150(120) & -0.045(3) & -0.024(2) & 0.051(3) & 0.076(5) \\
33\_203 & 10 & 17.79(0.9) & -0.1170(180) & -0.044(2) & -0.017(3) & 0.055(3) & 0.076(4) \\
33\_205 & 14 & 6.77(0.26) & -0.0270(40) & -0.050(3) & -0.021(3) & 0.058(4) & 0.108(7) \\
33\_206 & 13 & 10.00(0.38) & -0.0620(60) & -0.049(3) & -0.017(3) & 0.071(5) & 0.101(4) \\
33\_207 & 14 & 22.10(0.99) & -0.0900(100) & -0.055(3) & -0.024(5) & 0.063(3) & 0.096(4) \\
33\_208 & 13 & 26.30(1.54) & -0.0740(140) & -0.061(4) & -0.019(2) & 0.077(3) & 0.099(3) \\
33\_209 & 7 & 23.70(1.68) & -0.0870(120) & -0.053(4) & -0.012(4) & 0.071(4) & 0.096(4) \\
33\_210 & 10 & 24.30(1.64) & -0.0700(100) & -0.055(4) & -0.017(5) & 0.070(3) & 0.094(3) \\
33\_211 & 13 & 20.90(0.95) & -0.0700(100) & -0.053(3) & -0.024(2) & 0.076(3) & 0.091(3) \\
33\_212 & 14 & 21.40(0.97) & -0.0860(90) & -0.048(3) & -0.021(4) & 0.067(3) & 0.092(3) \\
33\_213 & 10 & 20.90(1.13) & -0.0870(180) & -0.051(3) & -0.021(4) & 0.069(3) & 0.093(4) \\
33\_215 & 4 & 21.70(2.40) & -0.0980(310) & -0.045(3) & -0.019(4) & 0.056(3) & 0.076(3) \\
33\_216 & 9 & 21.50(0.89) & -0.0960(90) & -0.046(3) & -0.015(2) & 0.064(4) & 0.086(3) \\
33\_217 & 14 & 23.40(1.01) & -0.0820(70) & -0.057(3) & -0.019(3) & 0.066(4) & 0.090(5) \\
33\_218 & 13 & 23.00(1.16) & -0.0890(110) & -0.049(4) & -0.024(2) & 0.067(3) & 0.086(3) \\
33\_219 & 14 & 22.30(1.40) & -0.0840(80) & -0.058(2) & -0.016(2) & 0.067(3) & 0.091(3) \\
33\_220 & 13 & 24.00(1.28) & -0.0890(120) & -0.047(4) & -0.020(4) & 0.069(3) & 0.079(3) \\
33\_221 & 13 & 21.15(0.81) & -0.0960(80) & -0.043(3) & -0.020(4) & 0.065(3) & 0.082(3) \\
33\_222 & 13 & 22.40(1.48) & -0.0960(110) & -0.051(3) & -0.018(2) & 0.065(3) & 0.082(3) \\
33\_223 & 12 & 22.00(2.61) & -0.1060(180) & -0.053(2) & -0.013(2) & 0.065(3) & 0.084(4) \\
33\_224 & 14 & 25.60(1.21) & -0.0800(90) & -0.050(2) & -0.022(3) & 0.068(3) & 0.086(3) \\
33\_225 & 13 & 23.30(0.93) & -0.0970(90) & -0.049(3) & -0.020(2) & 0.068(3) & 0.085(3) \\
33\_226 & 13 & 24.50(0.99) & -0.0980(90) & -0.049(3) & -0.021(3) & 0.064(3) & 0.081(3) \\
\hline            
\end{tabular}
 \end{small}
\end{table*} 

\begin{table*}[!ht]
\label{Table11}
 \centering
 \begin{small}
  \caption{Z Cha hot spot parameters for TESS sector 37.} 
\bigskip
\begin{tabular}{|l|c|c|c|c|c|c|c|}
\hline
No. of & No. of  & Hot spot & Phase of hot spot & \multicolumn{4}{|c|}{Phases of contact}\\
\cline{5-8}
eclipse & eclipses & amplitude & max brightness & & & &\\
group & & $A_{s,max} [\%]$ & $\phi_{max}$ & $\phi_1$ & $\phi_2$ & $\phi_3$ & $\phi_4$\\
\hline          
37\_308 & 2 & 25.00(2.32) & -0.0970(260) & -0.062(4) & -0.014(3) & 0.069(5) & 0.104(5) \\
37\_309 & 14 & 22.56(0.71) & -0.1110(70) & -0.047(3) & -0.021(2) & 0.055(3) & 0.082(4) \\
37\_310 & 13 & 21.00(0.59) & -0.1130(90) & -0.047(2) & -0.020(3) & 0.061(3) & 0.083(3) \\
37\_311 & 14 & 21.20(0.75) & -0.1100(80) & -0.051(3) & -0.016(5) & 0.058(3) & 0.080(3) \\
37\_312 & 13 & 20.40(0.85) & -0.1120(90) & -0.050(2) & -0.016(2) & 0.058(3) & 0.080(3) \\
37\_313 & 10 & 23.80(1.29) & -0.1180(110) & -0.049(3) & -0.013(5) & 0.057(3) & 0.084(4) \\
37\_314 & 14 & 21.60(1.01) & -0.1230(120) & -0.045(2) & -0.013(4) & 0.051(3) & 0.078(3) \\
37\_315 & 13 & 19.60(0.55) & -0.1190(140) & -0.045(3) & -0.013(3) & 0.051(3) & 0.076(4) \\
37\_316 & 14 & 21.70(0.87) & -0.1200(140) & -0.045(3) & -0.021(3) & 0.053(3) & 0.076(3) \\
37\_317 & 12 & 21.60(1.37) & -0.1020(210) & -0.046(3) & -0.015(4) & 0.052(3) & 0.083(4) \\
37\_318 & 13 & 20.80(0.98) & -0.1140(110) & -0.044(3) & -0.020(4) & 0.051(4) & 0.079(4) \\
37\_322 & 10 & 22.30(2.18) & -0.1260(320) & -0.048(3) & -0.019(3) & 0.054(3) & 0.082(5) \\
37\_323 & 13 & 20.60(0.89) & -0.1100(100) & -0.047(3) & -0.022(2) & 0.054(3) & 0.080(4) \\
37\_324 & 13 & 20.90(1.45) & -0.1050(130) & -0.048(3) & -0.023(2) & 0.055(3) & 0.080(3) \\
37\_325 & 13 & 21.90(1.19) & -0.1090(90) & -0.045(2) & -0.015(3) & 0.051(3) & 0.079(3) \\
37\_326 & 13 & 22.80(1.83) & -0.0980(230) & -0.043(3) & -0.019(5) & 0.048(4) & 0.079(4) \\
37\_327 & 13 & 21.60(1.36) & -0.1080(130) & -0.046(3) & -0.019(3) & 0.051(3) & 0.076(3) \\
37\_328 & 14 & 22.60(1.44) & -0.1220(110) & -0.045(3) & -0.018(2) & 0.053(3) & 0.079(4) \\
37\_329 & 13 & 21.70(1.92) & -0.1140(160) & -0.043(3) & -0.018(3) & 0.050(3) & 0.073(2) \\
37\_330 & 14 & 24.80(1.79) & -0.1110(170) & -0.042(2) & -0.018(3) & 0.047(3) & 0.072(3) \\
37\_331 & 13 & 24.50(1.38) & -0.1190(130) & -0.045(3) & -0.018(3) & 0.049(3) & 0.079(4) \\
37\_332 & 7 & 16.90(2.0) & -0.1360(450) & -0.041(2) & -0.018(3) & 0.049(3) & 0.073(3) \\
\hline            
\end{tabular}
 \end{small}
\end{table*} 

\begin{table*}[!ht]
\label{Table12}
 \centering
 \begin{small}
  \caption{Z Cha hot spot parameters for TESS sector 38.} 
\bigskip
\begin{tabular}{|l|c|c|c|c|c|c|c|}
\hline
No. of & No. of  & Hot spot & Phase of hot spot & \multicolumn{4}{|c|}{Phases of contact}\\
\cline{5-8}
eclipse & eclipses & amplitude & max brightness & & & &\\
group & & $A_{s,max} [\%]$ & $\phi_{max}$ & $\phi_1$ & $\phi_2$ & $\phi_3$ & $\phi_4$\\
\hline          
38\_336 & 8 & 20.10(2.34) & -0.0860(150) & -0.055(3) & -0.016(3) & 0.070(5) & 0.098(5) \\
38\_337 & 11 & 23.30(1.98) & -0.0850(120) & -0.056(3) & -0.016(2) & 0.068(3) & 0.094(4) \\
38\_338 & 12 & 22.00(1.44) & -0.0860(110) & -0.047(4) & -0.021(2) & 0.065(3) & 0.086(3) \\
38\_339 & 13 & 24.20(1.85) & -0.0800(130) & -0.048(3) & -0.021(3) & 0.057(3) & 0.090(4) \\
38\_340 & 12 & 21.90(1.17) & -0.0770(80) & -0.048(3) & -0.016(3) & 0.061(4) & 0.080(3) \\
38\_341 & 8 & 18.70(2.41) & -0.1160(270) & -0.057(3) & -0.017(3) & 0.069(3) & 0.089(3) \\
38\_342 & 8 & 23.10(1.33) & -0.0810(110) & -0.051(3) & -0.014(2) & 0.067(3) & 0.089(4) \\
38\_343 & 11 & 27.20(1.34) & -0.0950(80) & -0.051(3) & -0.012(3) & 0.065(3) & 0.092(3) \\
38\_344 & 14 & 25.50(1.03) & -0.1020(80) & -0.050(3) & -0.022(4) & 0.065(3) & 0.085(3) \\
38\_345 & 13 & 24.80(1.34) & -0.1110(150) & -0.051(4) & -0.024(4) & 0.065(3) & 0.075(3) \\
38\_347 & 5 & 25.40(2.48) & -0.0930(180) & -0.051(3) & -0.017(2) & 0.061(3) & 0.088(3) \\
38\_348 & 5 & 27.10(2.01) & -0.1100(200) & -0.051(3) & -0.017(5) & 0.062(3) & 0.084(4) \\
38\_350 & 5 & 27.60(2.98) & -0.0900(200) & -0.048(3) & -0.010(3) & 0.054(3) & 0.077(4) \\
38\_351 & 11 & 25.90(2.38) & -0.0980(170) & -0.050(3) & -0.018(3) & 0.056(3) & 0.082(3) \\
38\_352 & 13 & 23.70(2.22) & -0.1010(230) & -0.055(3) & -0.015(2) & 0.062(3) & 0.080(3) \\
38\_353 & 13 & 24.00(2.02) & -0.0980(120) & -0.049(3) & -0.020(3) & 0.057(3) & 0.079(3) \\
38\_354 & 14 & 24.10(1.7) & -0.0910(130) & -0.051(3) & -0.012(2) & 0.061(3) & 0.081(3) \\
38\_355 & 10 & 24.50(2.69) & -0.0900(400) & -0.055(2) & -0.013(3) & 0.064(3) & 0.085(3) \\
38\_356 & 14 & 22.70(2.91) & -0.1020(250) & -0.050(3) & -0.012(2) & 0.055(2) & 0.078(3) \\
38\_357 & 13 & 24.60(1.21) & -0.0970(90) & -0.053(3) & -0.012(4) & 0.061(3) & 0.080(2) \\
38\_358 & 14 & 21.80(1.23) & -0.1050(130) & -0.053(3) & -0.015(2) & 0.061(3) & 0.080(3) \\
38\_359 & 13 & 23.30(1.52) & -0.0940(150) & -0.046(3) & -0.018(5) & 0.055(3) & 0.080(3) \\
38\_360 & 5 & 23.50(2.57) & -0.0850(170) & -0.057(3) & -0.010(3) & 0.063(4) & 0.080(4) \\
\hline            
\end{tabular}
 \end{small}
\end{table*} 

\begin{table*}[!ht]
\label{Table13}
 \centering
 \begin{small}
  \caption{Z Cha hot spot parameters for TESS sector 39.} 
\bigskip
\begin{tabular}{|l|c|c|c|c|c|c|c|}
\hline
No. of & No. of  & Hot spot & Phase of hot spot & \multicolumn{4}{|c|}{Phases of contact}\\
\cline{5-8}
eclipse & eclipses & amplitude & max brightness & & & &\\
group & & $A_{s,max} [\%]$ & $\phi_{max}$ & $\phi_1$ & $\phi_2$ & $\phi_3$ & $\phi_4$\\
\hline          
39\_362 & 13 & 22.60(1.47) & -0.0910(90) & -0.051(3) & -0.017(3) & 0.057(4) & 0.085(3) \\
39\_363 & 14 & 21.70(1.62) & -0.0810(110) & -0.057(3) & -0.017(2) & 0.062(3) & 0.076(3) \\
39\_364 & 13 & 22.90(2.5) & -0.0910(230) & -0.054(4) & -0.017(4) & 0.056(3) & 0.080(3) \\
39\_365 & 13 & 22.90(2.6) & -0.0980(210) & -0.050(3) & -0.019(4) & 0.054(3) & 0.075(3) \\
39\_366 & 11 & 21.80(1.75) & -0.0940(110) & -0.049(3) & -0.018(4) & 0.054(3) & 0.078(3) \\
39\_367 & 13 & 21.20(3.11) & -0.0800(300) & -0.052(3) & -0.019(3) & 0.055(3) & 0.080(4) \\
39\_368 & 13 & 22.90(1.57) & -0.1150(150) & -0.045(3) & -0.019(3) & 0.056(3) & 0.077(3) \\
39\_369 & 13 & 23.30(1.23) & -0.1100(100) & -0.047(3) & -0.019(4) & 0.058(3) & 0.074(3) \\
39\_370 & 14 & 24.10(1.61) & -0.0950(120) & -0.050(3) & -0.012(3) & 0.056(3) & 0.079(4) \\
39\_371 & 13 & 22.00(2.23) & -0.1100(130) & -0.050(4) & -0.020(3) & 0.056(3) & 0.076(3) \\
39\_372 & 10 & 22.10(1.44) & -0.1060(140) & -0.050(3) & -0.017(3) & 0.056(3) & 0.069(4) \\
39\_373 & 14 & 24.30(1.35) & -0.0950(110) & -0.047(3) & -0.019(4) & 0.053(3) & 0.075(3) \\
39\_374 & 10 & 21.80(1.85) & -0.0920(150) & -0.047(3) & -0.015(3) & 0.052(3) & 0.073(3) \\
39\_376 & 13 & 22.60(1.66) & -0.1050(130) & -0.046(2) & -0.015(3) & 0.053(3) & 0.078(3) \\
39\_377 & 14 & 22.40(2.23) & -0.1090(130) & -0.046(3) & -0.012(3) & 0.049(3) & 0.078(5) \\
39\_378 & 12 & 23.30(2.02) & -0.1080(170) & -0.048(3) & -0.017(4) & 0.053(3) & 0.078(3) \\
39\_379 & 10 & 25.00(2.18) & -0.1000(200) & -0.047(3) & -0.015(3) & 0.052(3) & 0.078(4) \\
39\_380 & 14 & 17.50(2.11) & -0.1350(270) & -0.047(3) & -0.015(3) & 0.051(3) & 0.079(4) \\
39\_381 & 10 & 2.80(0.23) & -0.0220(60) & -0.045(3) & -0.016(4) & 0.064(4) & 0.119(5) \\
39\_382 & 14 & 5.41(0.23) & -0.0099(44) & -0.046(4) & -0.016(4) & 0.069(4) & 0.128(5) \\
39\_383 & 13 & 9.70(0.48) & -0.0430(60) & -0.051(3) & -0.011(3) & 0.072(4) & 0.107(4) \\
39\_384 & 14 & 17.60(4.23) & -0.0570(510) & -0.048(3) & -0.021(5) & 0.070(4) & 0.095(4) \\
39\_385 & 13 & 24.30(1.6) & -0.0930(150) & -0.054(3) & -0.017(3) & 0.070(4) & 0.108(4) \\
39\_386 & 13 & 23.40(1.56) & -0.0850(110) & -0.057(3) & -0.014(3) & 0.067(4) & 0.095(3) \\
39\_387 & 14 & 22.00(1.93) & -0.0740(130) & -0.057(4) & -0.014(3) & 0.066(3) & 0.097(3) \\
39\_388 & 10 & 20.70(2.97) & -0.0750(160) & -0.054(4) & -0.014(3) & 0.063(4) & 0.098(4) \\
39\_389 & 9 & 22.10(1.31) & -0.0900(100) & -0.045(3) & -0.013(4) & 0.073(4) & 0.106(5) \\
\hline            
\end{tabular}
 \end{small}
\end{table*} 

\begin{table*}[!ht]
\label{Table14}
 \centering
 \begin{small}
  \caption{Z Cha hot spot parameters for TESS sector 87.} 
\bigskip
\begin{tabular}{|l|c|c|c|c|c|c|c|}
\hline
No. of & No. of  & Hot spot & Phase of hot spot & \multicolumn{4}{|c|}{Phases of contact}\\
\cline{5-8}
eclipse & eclipses & amplitude & max brightness & & & &\\
group & & $A_{s,max} [\%]$ & $\phi_{max}$ & $\phi_1$ & $\phi_2$ & $\phi_3$ & $\phi_4$\\
\hline          
87\_666 & 8 & 17.30(1.96) & -0.0660(150) & -0.053(2) & -0.021(2) & 0.060(3) & 0.099(3) \\
87\_667 & 13 & 14.50(1.5) & -0.0780(340) & -0.055(3) & -0.020(2) & 0.062(3) & 0.093(3) \\
87\_668 & 14 & 11.70(1.04) & -0.0860(160) & -0.043(3) & -0.018(4) & 0.064(3) & 0.087(3) \\
87\_669 & 5 & 13.40(1.88) & -0.1220(230) & -0.057(4) & -0.018(3) & 0.060(3) & 0.085(3) \\
87\_670 & 11 & 9.60(1.46) & -0.1390(330) & -0.043(3) & -0.019(3) & 0.063(6) & 0.095(5) \\
87\_671 & 14 & 11.90(1.36) & -0.0720(210) & -0.049(3) & -0.019(2) & 0.058(4) & 0.096(3) \\
87\_672 & 13 & 8.50(0.96) & -0.1100(300) & -0.048(3) & -0.022(2) & 0.056(3) & 0.093(4) \\
87\_673 & 14 & 10.30(1.48) & -0.0900(200) & -0.053(3) & -0.020(3) & 0.060(4) & 0.095(4) \\
87\_674 & 7 & 14.00(3.16) & -0.0200(1400) & -0.060(3) & -0.025(5) & 0.064(4) & 0.087(4) \\
87\_675 & 9 & 11.80(3.77) & -0.0920(450) & -0.057(3) & -0.027(2) & 0.061(4) & 0.082(3) \\
87\_676 & 3 & 10.30(1.68) & -0.1200(400) & -0.062(3) & -0.021(4) & 0.073(5) & 0.103(5) \\
87\_680 & 10 & 10.90(0.93) & -0.1380(250) & -0.054(3) & -0.012(4) & 0.071(5) & 0.094(5) \\
87\_681 & 13 & 12.30(1.23) & -0.0710(120) & -0.055(3) & -0.021(2) & 0.063(3) & 0.093(3) \\
87\_682 & 14 & 12.60(1.33) & -0.1000(400) & -0.063(3) & -0.022(2) & 0.069(3) & 0.089(3) \\
87\_683 & 7 & 16.00(1.55) & -0.1000(200) & -0.053(3) & -0.016(3) & 0.064(3) & 0.094(3) \\
87\_684 & 13 & 15.40(1.14) & -0.1200(200) & -0.048(3) & -0.018(3) & 0.056(3) & 0.087(4) \\
87\_685 & 14 & 16.20(1.26) & -0.0960(160) & -0.051(3) & -0.023(3) & 0.060(3) & 0.082(3) \\
87\_686 & 11 & 12.50(0.98) & -0.0770(110) & -0.043(2) & -0.014(3) & 0.061(4) & 0.091(3) \\
87\_687 & 13 & 15.10(1.78) & -0.0980(170) & -0.048(3) & -0.016(3) & 0.055(4) & 0.085(4) \\
87\_688 & 10 & 12.20(2.22) & -0.1100(400) & -0.053(3) & -0.015(3) & 0.060(3) & 0.085(4) \\
87\_689 & 5 & 11.70(1.66) & -0.1050(250) & -0.050(3) & -0.023(3) & 0.058(4) & 0.090(4) \\
\hline            
\end{tabular}
 \end{small}
\end{table*} 

\begin{table*}[!ht]
\label{Table15}
 \centering
 \begin{small}
  \caption{Z Cha hot spot parameters for TESS sector 90.} 
\bigskip
\begin{tabular}{|l|c|c|c|c|c|c|c|}
\hline
No. of & No. of  & Hot spot & Phase of hot spot & \multicolumn{4}{|c|}{Phases of contact}\\
\cline{5-8}
eclipse & eclipses & amplitude & max brightness & & & &\\
group & & $A_{s,max} [\%]$ & $\phi_{max}$ & $\phi_1$ & $\phi_2$ & $\phi_3$ & $\phi_4$\\
\hline          
90\_747 & 10 & 20.00(0.92) & -0.0990(90) & -0.047(3) & -0.017(2) & 0.060(3) & 0.095(3) \\
90\_748 & 11 & 21.80(0.87) & -0.0878(82) & -0.049(3) & -0.025(3) & 0.059(3) & 0.082(3) \\
90\_749 & 14 & 19.60(1.23) & -0.0930(110) & -0.047(2) & -0.016(2) & 0.053(3) & 0.095(3) \\
90\_750 & 13 & 21.90(1.33) & -0.0870(110) & -0.053(3) & -0.021(3) & 0.062(3) & 0.089(3) \\
90\_751 & 14 & 22.20(1.13) & -0.0961(81) & -0.051(3) & -0.015(2) & 0.058(3) & 0.086(3) \\
90\_752 & 12 & 21.70(1.49) & -0.0800(100) & -0.052(3) & -0.015(3) & 0.058(3) & 0.085(4) \\
90\_753 & 9 & 19.90(1.04) & -0.1050(120) & -0.053(3) & -0.016(3) & 0.063(4) & 0.089(4) \\
90\_754 & 12 & 18.40(0.73) & -0.1200(100) & -0.042(3) & -0.020(2) & 0.063(3) & 0.091(4) \\
90\_755 & 13 & 18.70(1.26) & -0.1120(110) & -0.054(3) & -0.019(3) & 0.061(4) & 0.094(4) \\
90\_756 & 12 & 21.40(1.1) & -0.0890(80) & -0.051(3) & -0.020(2) & 0.064(3) & 0.082(3) \\
90\_757 & 13 & 21.60(2.06) & -0.0910(180) & -0.058(3) & -0.013(3) & 0.062(3) & 0.091(3) \\
90\_758 & 10 & 22.20(1.82) & -0.0750(170) & -0.048(3) & -0.017(2) & 0.055(4) & 0.086(4) \\
90\_759 & 3 & 23.60(3.09) & -0.0590(240) & -0.052(3) & -0.017(3) & 0.061(4) & 0.087(4) \\
90\_761 & 9 & 22.10(1.65) & -0.0850(120) & -0.048(3) & -0.012(3) & 0.055(3) & 0.086(4) \\
90\_762 & 13 & 21.40(1.37) & -0.0900(100) & -0.046(3) & -0.020(2) & 0.056(3) & 0.086(3) \\
90\_763 & 14 & 22.60(1.11) & -0.0820(80) & -0.046(3) & -0.018(3) & 0.058(3) & 0.092(3) \\
90\_764 & 13 & 21.90(1.02) & -0.0950(91) & -0.047(2) & -0.024(4) & 0.067(3) & 0.081(3) \\
90\_765 & 13 & 23.60(1.44) & -0.1040(170) & -0.046(2) & -0.024(3) & 0.052(3) & 0.090(4) \\
90\_766 & 11 & 22.90(1.01) & -0.1000(100) & -0.054(3) & -0.016(4) & 0.062(3) & 0.090(4) \\
90\_767 & 13 & 20.50(1.31) & -0.0910(110) & -0.050(3) & -0.021(2) & 0.055(3) & 0.082(3) \\
90\_768 & 9 & 21.20(0.95) & -0.0990(110) & -0.046(3) & -0.015(3) & 0.058(3) & 0.079(4) \\
90\_769 & 12 & 22.40(1.98) & -0.0880(210) & -0.054(3) & -0.024(3) & 0.061(3) & 0.083(4) \\
90\_770 & 13 & 21.90(1.56) & -0.0960(120) & -0.052(3) & -0.019(3) & 0.056(3) & 0.081(3) \\
90\_771 & 13 & 22.20(0.8) & -0.1070(80) & -0.048(3) & -0.015(3) & 0.068(3) & 0.081(3) \\
90\_772 & 10 & 24.50(2.9) & -0.0880(250) & -0.053(3) & -0.023(3) & 0.056(3) & 0.077(3) \\
\hline            
\end{tabular}
 \end{small}
\end{table*} 

\begin{table*}[!ht]
\label{Table16}
 \centering
 \begin{small}
  \caption{Z Cha hot spot parameters for TESS sector 93.}
\bigskip
\begin{tabular}{|l|c|c|c|c|c|c|c|}
\hline
No. of & No. of  & Hot spot & Phase of hot spot & \multicolumn{4}{|c|}{Phases of contact}\\
\cline{5-8}
eclipse & eclipses & amplitude & max brightness & & & &\\
group & & $A_{s,max} [\%]$ & $\phi_{max}$ & $\phi_1$ & $\phi_2$ & $\phi_3$ & $\phi_4$\\
\hline          
93\_830 & 4 & 6.40(2.04) & -0.0480(280) & -0.042(3) & -0.023(2) & 0.049(4) & 0.076(5) \\
93\_831 & 14 & 13.77(0.54) & -0.1310(120) & -0.046(3) & -0.020(2) & 0.056(4) & 0.088(4) \\
93\_832 & 13 & 10.40(0.9) & -0.0750(120) & -0.044(3) & -0.014(2) & 0.050(4) & 0.098(3) \\
93\_834 & 14 & 14.90(1.05) & -0.1120(140) & -0.051(3) & -0.018(4) & 0.057(3) & 0.080(3) \\
93\_835 & 13 & 17.90(0.83) & -0.1100(100) & -0.052(2) & -0.017(2) & 0.058(3) & 0.081(3) \\
93\_836 & 7 & 12.90(1.18) & -0.0370(80) & -0.046(3) & -0.018(3) & 0.050(3) & 0.072(3) \\
93\_837 & 13 & 7.70(1.53) & -0.1130(240) & -0.044(3) & -0.024(3) & 0.047(4) & 0.066(4) \\
93\_838 & 13 & 18.20(1.36) & -0.0850(110) & -0.046(3) & -0.024(3) & 0.051(4) & 0.075(4) \\
93\_839 & 14 & 15.30(1.61) & -0.0620(110) & -0.051(3) & -0.023(3) & 0.055(3) & 0.079(3) \\
93\_840 & 13 & 9.60(1.34) & -0.0440(440) & -0.046(3) & -0.023(3) & 0.050(3) & 0.079(5) \\
93\_841 & 6 & 11.80(1.36) & -0.0600(180) & -0.049(3) & -0.021(2) & 0.056(4) & 0.085(5) \\
93\_844 & 13 & 12.10(0.92) & -0.0800(140) & -0.051(3) & -0.021(3) & 0.057(3) & 0.076(3) \\
93\_845 & 13 & 14.37(0.72) & -0.1150(150) & -0.070(3) & -0.019(2) & 0.086(5) & 0.113(6) \\
93\_846 & 14 & 15.70(1.27) & -0.0950(140) & -0.049(3) & -0.023(2) & 0.053(2) & 0.080(4) \\
93\_847 & 13 & 8.90(1.1) & -0.0490(150) & -0.047(3) & -0.024(3) & 0.053(3) & 0.075(3) \\
93\_848 & 13 & 9.60(1.07) & -0.0570(140) & -0.051(3) & -0.022(3) & 0.057(3) & 0.074(3) \\
93\_849 & 9 & 11.20(1.35) & -0.0900(220) & -0.047(2) & -0.022(6) & 0.051(3) & 0.068(3) \\
93\_850 & 11 & 15.30(1.64) & -0.0720(210) & -0.053(3) & -0.013(3) & 0.057(3) & 0.082(3) \\
93\_851 & 13 & 9.42(0.72) & -0.1070(320) & -0.044(3) & -0.020(3) & 0.051(3) & 0.071(3) \\
93\_852 & 12 & 8.90(1.23) & -0.1010(160) & -0.047(3) & -0.019(3) & 0.052(3) & 0.071(4) \\
93\_853A & 10 & 11.00(1.64) & -0.1040(240) & -0.047(3) & -0.013(3) & 0.050(3) & 0.067(3) \\
93\_853B & 4 & 3.86(0.52) & -0.0560(160) & -0.060(3) & -0.030(5) & 0.067(3) & 0.085(3) \\
93\_854 & 6 & 2.45(0.33) & 0.0150(90) & -0.050(5) & -0.030(5) & 0.072(4) & 0.090(5) \\
\hline            
\end{tabular}
 \end{small}
\end{table*} 

\begin{table*}[!ht]
\label{Table17}
 \centering
 \begin{small}
  \caption{Z Cha hot spot parameters for TESS sector 94.} 
\bigskip
\begin{tabular}{|l|c|c|c|c|c|c|c|}
\hline
No. of & No. of  & Hot spot & Phase of hot spot & \multicolumn{4}{|c|}{Phases of contact}\\
\cline{5-8}
eclipse & eclipses & amplitude & max brightness & & & &\\
group & & $A_{s,max} [\%]$ & $\phi_{max}$ & $\phi_1$ & $\phi_2$ & $\phi_3$ & $\phi_4$\\
\hline          
94\_857 & 6 & 17.20(1.76) & -0.0600(100) & -0.053(3) & -0.021(3) & 0.063(3) & 0.092(4) \\
94\_858 & 9 & 14.90(2.14) & -0.0740(270) & -0.054(3) & -0.021(3) & 0.061(3) & 0.085(3) \\
94\_859 & 13 & 16.20(1.91) & -0.0700(200) & -0.055(3) & -0.020(3) & 0.061(3) & 0.090(4) \\
94\_860 & 11 & 15.00(2.27) & -0.0750(170) & -0.055(3) & -0.020(4) & 0.061(3) & 0.086(3) \\
94\_861 & 9 & 17.10(1.4) & -0.0950(240) & -0.051(3) & -0.017(3) & 0.060(3) & 0.087(3) \\
94\_862 & 10 & 20.60(4.77) & -0.0640(180) & -0.054(3) & -0.021(2) & 0.057(3) & 0.084(3) \\
94\_863 & 13 & 18.40(1.54) & -0.0880(110) & -0.054(3) & -0.020(3) & 0.058(3) & 0.086(3) \\
94\_864 & 12 & 20.30(1.44) & -0.1270(220) & -0.052(3) & -0.021(3) & 0.058(3) & 0.082(4) \\
94\_865 & 13 & 18.90(2.08) & -0.0920(160) & -0.055(3) & -0.018(2) & 0.059(3) & 0.081(3) \\
94\_866 & 13 & 19.00(1.0) & -0.1040(120) & -0.050(3) & -0.018(3) & 0.058(3) & 0.089(4) \\
94\_867 & 13 & 18.40(1.55) & -0.0710(120) & -0.052(3) & -0.019(2) & 0.057(3) & 0.083(4) \\
94\_870 & 2 & 18.80(2.93) & -0.0600(300) & -0.051(4) & -0.021(3) & 0.056(4) & 0.087(4) \\
94\_871 & 12 & 17.30(1.55) & -0.0960(150) & -0.051(3) & -0.013(3) & 0.056(3) & 0.085(4) \\
94\_872 & 13 & 18.70(1.27) & -0.0910(110) & -0.051(3) & -0.015(3) & 0.062(3) & 0.081(3) \\
94\_873 & 13 & 19.50(1.73) & -0.1310(190) & -0.051(3) & -0.015(3) & 0.055(3) & 0.084(5) \\
94\_874 & 9 & 19.60(1.68) & -0.1490(230) & -0.049(3) & -0.014(3) & 0.052(4) & 0.078(4) \\
94\_876 & 11 & 22.10(1.8) & -0.0720(110) & -0.053(3) & -0.019(3) & 0.058(4) & 0.081(4) \\
94\_877 & 12 & 20.10(1.49) & -0.1240(210) & -0.047(3) & -0.019(2) & 0.050(3) & 0.071(3) \\
94\_878 & 11 & 22.90(1.52) & -0.0880(110) & -0.051(3) & -0.017(3) & 0.055(3) & 0.073(4) \\
94\_879 & 13 & 19.40(1.37) & -0.1060(140) & -0.051(3) & -0.016(3) & 0.056(3) & 0.074(3) \\
94\_880 & 11 & 19.30(1.92) & -0.0920(220) & -0.050(3) & -0.016(3) & 0.056(3) & 0.076(4) \\
\hline            
\end{tabular}
 \end{small}
\end{table*} 

\begin{table*}[!ht]
\label{Table18}
 \centering
 \begin{small}
  \caption{Z Cha hot spot parameters for TESS sector 97.} 
\bigskip
\begin{tabular}{|l|c|c|c|c|c|c|c|}
\hline
No. of & No. of  & Hot spot & Phase of hot spot & \multicolumn{4}{|c|}{Phases of contact}\\
\cline{5-8}
eclipse & eclipses & amplitude & max brightness & & & &\\
group & & $A_{s,max} [\%]$ & $\phi_{max}$ & $\phi_1$ & $\phi_2$ & $\phi_3$ & $\phi_4$\\
\hline          
97\_936 & 7 & 18.60(2.14) & -0.0890(250) & -0.052(3) & -0.007(3) & 0.059(3) & 0.115(4) \\
97\_937 & 13 & 19.30(1.97) & -0.0830(220) & -0.056(3) & -0.006(2) & 0.061(3) & 0.095(4) \\
97\_938 & 14 & 17.70(1.31) & -0.1000(100) & -0.055(3) & -0.009(2) & 0.061(3) & 0.096(3) \\
97\_939 & 12 & 17.10(2.22) & -0.0810(140) & -0.058(4) & -0.014(3) & 0.060(3) & 0.085(3) \\
97\_940 & 9 & 18.80(1.64) & -0.0850(120) & -0.049(3) & -0.014(4) & 0.054(3) & 0.077(3) \\
97\_941 & 13 & 21.00(1.12) & -0.0790(110) & -0.051(3) & -0.018(3) & 0.064(4) & 0.094(4) \\
97\_942 & 13 & 22.60(2.38) & -0.0990(150) & -0.052(3) & -0.015(2) & 0.057(3) & 0.084(4) \\
97\_943 & 14 & 21.50(1.72) & -0.0760(110) & -0.052(3) & -0.014(4) & 0.055(3) & 0.080(3) \\
97\_944 & 10 & 21.70(1.4) & -0.1020(120) & -0.055(3) & -0.014(3) & 0.061(4) & 0.096(4) \\
97\_945 & 13 & 19.10(1.69) & -0.0910(140) & -0.055(3) & -0.012(3) & 0.062(3) & 0.099(4) \\
97\_946 & 10 & 19.60(1.93) & -0.0930(140) & -0.054(3) & -0.013(3) & 0.059(3) & 0.095(4) \\
97\_950 & 8 & 19.30(2.28) & -0.0600(200) & -0.057(3) & -0.017(2) & 0.060(3) & 0.083(3) \\
97\_951 & 13 & 16.40(1.18) & -0.0920(130) & -0.057(3) & -0.016(4) & 0.064(4) & 0.095(3) \\
97\_952 & 13 & 18.50(1.85) & -0.0830(170) & -0.054(3) & -0.016(3) & 0.059(3) & 0.083(4) \\
97\_953 & 13 & 18.00(1.4) & -0.0780(130) & -0.050(3) & -0.014(3) & 0.056(4) & 0.084(4) \\
97\_954 & 9 & 22.80(1.89) & -0.0900(200) & -0.052(3) & -0.014(3) & 0.056(3) & 0.078(3) \\
97\_955 & 13 & 19.80(2.41) & -0.0840(270) & -0.052(3) & -0.011(3) & 0.053(4) & 0.086(5) \\
97\_956 & 12 & 18.70(1.11) & -0.0880(120) & -0.057(3) & -0.013(3) & 0.065(3) & 0.097(4) \\
97\_957 & 13 & 21.90(1.51) & -0.0740(220) & -0.055(3) & -0.014(3) & 0.060(3) & 0.084(3) \\
97\_958 & 11 & 18.80(1.63) & -0.0740(140) & -0.055(3) & -0.012(4) & 0.059(3) & 0.079(3) \\
97\_959 & 13 & 20.90(1.59) & -0.0860(130) & -0.052(3) & -0.011(3) & 0.055(3) & 0.081(4) \\
97\_960 & 4 & 16.80(2.96) & -0.1300(300) & -0.049(3) & -0.014(3) & 0.056(4) & 0.084(4) \\
97\_964 & 8 & 20.30(2.91) & -0.0930(170) & -0.049(3) & -0.013(3) & 0.052(3) & 0.081(3) \\
97\_965 & 12 & 19.90(1.77) & -0.0840(130) & -0.054(3) & -0.012(4) & 0.057(3) & 0.084(4) \\
97\_966 & 13 & 19.30(2.42) & -0.0910(250) & -0.055(3) & -0.019(3) & 0.057(3) & 0.078(3) \\
97\_967 & 9 & 23.00(1.98) & -0.1010(180) & -0.047(3) & -0.019(3) & 0.052(3) & 0.082(3) \\
97\_968 & 12 & 21.80(1.43) & -0.0940(130) & -0.047(2) & -0.022(2) & 0.051(3) & 0.077(3) \\
97\_969 & 12 & 20.10(1.33) & -0.0980(130) & -0.050(3) & -0.016(3) & 0.055(3) & 0.086(3) \\
97\_970 & 12 & 22.80(1.53) & -0.0910(80) & -0.047(3) & -0.015(3) & 0.052(3) & 0.082(3) \\
97\_971 & 14 & 18.10(1.35) & -0.1100(130) & -0.052(3) & -0.019(3) & 0.059(3) & 0.076(3) \\
97\_972 & 12 & 19.50(1.18) & -0.1190(150) & -0.052(3) & -0.016(3) & 0.057(3) & 0.079(3) \\
97\_973 & 13 & 19.80(1.84) & -0.0930(150) & -0.058(3) & -0.022(2) & 0.062(3) & 0.081(4) \\
97\_974 & 5 & 19.70(1.64) & -0.1230(160) & -0.047(3) & -0.018(3) & 0.052(3) & 0.077(4) \\
97\_978 & 5 & 17.60(3.83) & -0.1140(350) & -0.051(3) & -0.017(3) & 0.058(3) & 0.078(4) \\
97\_979 & 12 & 19.40(1.64) & -0.1040(150) & -0.047(2) & -0.022(2) & 0.052(3) & 0.081(3) \\
97\_980 & 9 & 19.00(3.97) & -0.0830(270) & -0.051(3) & -0.021(4) & 0.054(4) & 0.084(4) \\
97\_981 & 4 & 18.50(2.08) & -0.1070(180) & -0.047(3) & -0.010(3) & 0.055(3) & 0.085(5) \\
97\_982 & 12 & 17.40(1.99) & -0.1060(170) & -0.051(3) & -0.012(2) & 0.055(4) & 0.080(3) \\
97\_983 & 14 & 20.70(1.57) & -0.0840(160) & -0.051(3) & -0.016(3) & 0.056(3) & 0.079(4) \\
97\_984 & 13 & 16.60(1.18) & -0.1020(130) & -0.055(3) & -0.018(3) & 0.063(5) & 0.081(4) \\
97\_985 & 14 & 18.80(1.2) & -0.1100(140) & -0.047(3) & -0.023(3) & 0.052(3) & 0.073(4) \\
97\_986 & 13 & 16.40(1.43) & -0.1100(300) & -0.048(3) & -0.018(3) & 0.053(4) & 0.079(4) \\
97\_987 & 14 & 17.70(1.45) & -0.0790(120) & -0.054(3) & -0.015(3) & 0.057(3) & 0.075(5) \\\hline            
\end{tabular}
 \end{small}
\end{table*} 

\end{document}